\documentclass[sigconf, nonacm]{acmart}

\usepackage{pvldb}%

\renewcommand\vldbdoi{XX.XX/XXX.XX}
\renewcommand\vldbpages{XXX-XXX}
\renewcommand\vldbavailabilityurl{https://github.com/EdGaere/MessyDateTimes}

\usepackage[htt]{hyphenat}%
\usepackage{booktabs}%
\usepackage{threeparttable}%
\usepackage{multirow}
\usepackage{graphicx}
\usepackage{tabularx}
\usepackage{placeins}%
\usepackage{pdflscape}
\usepackage{lscape}
\usepackage{subfiles}

\usepackage{colortbl}

\usepackage{pgfplots}
\pgfplotsset{compat=1.18}
\usetikzlibrary{arrows.meta}%
\usetikzlibrary{decorations.pathreplacing}%
\newfontfamily\wildtt{DejaVuSansMono.ttf}[Scale=MatchLowercase]%
\newfontfamily\cjkfont{ipaexm.ttf}[Scale=MatchLowercase]
\newfontfamily\thaifont{Norasi.otf}[Scale=MatchLowercase]%
\newfontfamily\kofont{UnBatang.ttf}[Scale=MatchLowercase]%

\DeclareRobustCommand{\todo}[1]{\textcolor{magenta}{[\textbf{todo:}~#1]}}
\graphicspath{ {./Figures/img/} }

\newcommand{\wdcConfigs}{27}

\newcommand{\wdcDuFuzzyParse}{85.5}

\newcommand{\wdcRuleParsers}{16}
\newcommand{\wdcOpenModels}{12}
\newcommand{\wdcPropModels}{3}
\newcommand{\wdcLlmSystems}{144}
\newcommand{\wdcAllSystems}{171}

\newcommand{\wdcDistinctReadM}{2.5}
\newcommand{\wdcNormParsePct}{0.1}

\newcommand{\wdcPertTopWord}{four}

\newcommand{\wdcQuads}{136.8}
\newcommand{\wdcNoncanonicalM}{771.3}
\newcommand{\wdcDateTypedBn}{5.06}
\newcommand{\wdcCanonicalBn}{4.26}
\newcommand{\wdcCanonicalPct}{84.1}
\newcommand{\wdcEmptyM}{31.3}

\newcommand{\wdcOrderAmbiguousM}{33.8}
\newcommand{\wdcOrderAmbiguousOfPool}{13}
\newcommand{\wdcRetained}{220,070,731}
\newcommand{\wdcRetainedM}{220.1}
\newcommand{\wdcFormats}{144,500}
\newcommand{\wdcNonGregorianM}{1.3}

\newcommand{\wdcPatterns}{13,936}
\newcommand{\wdcFamilies}{100}

\newcommand{\covTabPattern}{91.5}

\newcommand{\wdcKneeBothParser}{91.4}

\newcommand{\wdcKneeBothProp}{99.3}

\newcommand{\covTabSources}{1,489}

\IfFileExists{Tables/summary_macros.tex}{\newcommand{\wdcSilverNotScored}{223}
\newcommand{\wdcControlStrings}{116}
\newcommand{\wdcControlShare}{1.1}

\newcommand{\wdcRuleParseCeiling}{90.0}

\newcommand{\wdcCauseZonesIn}{Thu Apr 01 00:00:00 JST 2021}

\newcommand{\wdcCauseZonesAcc}{39.9}
\newcommand{\wdcCauseZonesOut}{2021-04-01T00:00:00}
\newcommand{\wdcCauseIsoIn}{2023-03-07T15:27+3:00}

\newcommand{\wdcCauseIsoAcc}{11.7}
\newcommand{\wdcCauseMarkerIn}{11 Nov 2017, 17:52 PM}

\newcommand{\wdcCauseMarkerAcc}{11.3}
\newcommand{\wdcCauseGluedIn}{2024-08-05CEST17:53}

\newcommand{\wdcCauseLlmIn}{October 15, 2002 09:45 ET}
\newcommand{\wdcCauseLlmOut}{2002-10-15T09:45:00-05:00}
\newcommand{\wdcAbstBareShare}{94.7}

\newcommand{\wdcOutsideStrings}{8,032}
\newcommand{\wdcParserMove}{1.9}
\newcommand{\wdcGluedBest}{23.2}
\newcommand{\wdcGluedDateparser}{3.0}
\newcommand{\wdcBrokenIsoLoss}{66}
\newcommand{\wdcGoldTopMove}{1.3}

\newcommand{\wdcAbstLowWord}{eleven}

\newcommand{\wdcRuleParsersWord}{sixteen}

\newcommand{\wdcControlStrict}{99.4}

\newcommand{\wdcSilentPoolWord}{ten}
\newcommand{\wdcSilentPoolThreshold}{5}

}{}%

\newcommand{\wdcCascStrictClaudeBoth}{99.1}

\newcommand{\wdcCascRows}{10,421}

\IfFileExists{Tables/batched_macros.tex}{

\newcommand{\wdcBatclaudeKthousandMs}{153}

\newcommand{\wdcBatqwenKthousandBoth}{51.6}

\newcommand{\wdcBatqwenfamKthousandBoth}{71.8}

}{}%

\newcommand{\wdcHardShare}{1.3}

\newcommand{\wdcGoldErrOcc}{0.02}

\newcommand{\wdcGemmaErrOcc}{0.24}

\newcommand{\wdcFilterAgreeFmt}{97.0}
\newcommand{\wdcFilterAgreeRec}{98.9}

\newcommand{\wdcOutScope}{0.06}

\newcommand{\wdcOutScopeHi}{0.23}
\newcommand{\wdcCoverage}{1.0}

\newcommand{\wdcDoubtSilver}{1.4}
\newcommand{\wdcDoubtBronze}{1.6}

\newcommand{\wdcRefChangedOccPct}{0.4}

\newcommand{\wdcSilverStrings}{10,760}
\newcommand{\wdcSilverK}{10.8k}

\newcommand{\wdcHandOutsideGoldWord}{four}

\newcommand{\wdcIntroAllFailWord}{Five}

\newcommand{\wdcMultiPct}{0.05}

\IfFileExists{Tables/per_million_macros.tex}{

}{}%

\begin{document}

\title{MESSY DATETIMES: A Benchmark for Real-World Datetime Normalization}

\author{Edward Gaere}
\orcid{}
\affiliation{%
  \institution{ETH Zurich}
  \department{Department of Management, Technology and Economics}
  \city{Zurich}
  \country{Switzerland}
}
\email{egaere@ethz.ch}

\author{Florian von Wangenheim}
\affiliation{%
  \institution{ETH Zurich}
  \department{Department of Management, Technology and Economics}
  \city{Zurich}
  \country{Switzerland}
}
\email{fwangenheim@ethz.ch}

\begin{abstract}
{\setlength{\emergencystretch}{1.5em}%
We introduce MESSY DATETIMES, a benchmark of \wdcDistinctReadM{}~million distinct non-canonical datetime values in
three quality tiers, drawn from the full 2024-12 Web Data Commons corpus. Unlike datasets
of standard, rewritten or synthetic datetimes, this benchmark keeps each value verbatim, with month and
weekday names in many languages and scripts, day-first and month-first orders, 12-hour clocks, time zones, and values
that do not hold a complete date.\par}

In an ETL pipeline, every datetime value must be cast correctly: a datetime parsed wrongly either stops the load with
an exception or, worse, loads silently as a NULL or a wrong value. %
The challenge is the variety of formatting: a crawl of the web yields \wdcPatterns{} distinct datetime patterns. Prior to
this work, the accuracy of rule-based parsers and language models on this variety had not been measured.

Two tasks are evaluated: \emph{parsing} a value that holds a complete date into ISO~8601, and \emph{abstaining} on a
value that does not. Across the tested configurations, rule-based parsers peak at \wdcKneeBothParser\% and
language models at \wdcKneeBothProp\%, but a language model needs a GPU or API calls, adds latency and
may be unavailable in an ETL context. Silent errors are common: most rule-based configurations return a
wrong or made-up datetime for more than 5\% of the records.

Three options follow for practitioners: enable the strict setting of a rule-based parser where one exists, place a strict rule-based
parser in front of a language model, or, for single-format columns, have a language model write one parser per column.
The benchmark is released with a container for reproducibility.

\end{abstract}

\maketitle

\pagestyle{plain}

\section{Introduction}
\label{introduction}
\subsection{The importance of accurate datetime normalization}
\label{intro_importance}
Datetime normalization is part of data preparation, in which data engineers and
analysts standardize values such as names, addresses and dates during ETL or before analysis~\citep{rahm2000datacleaning,he2018tde}. \emph{Data
wrangling}~\citep{kandel2011wrangler} and data discovery are often the most
tedious and time-consuming part of an analysis~\citep{kandel2012enterprise}, and
exploratory data mining and cleaning, by one estimate, constitute 80\% of the effort~\citep{dasu2003exploratory}.
Dirty data, including values in mixed formats, can lead to unreliable analysis~\citep{chu2016datacleaning}. A datetime
column whose values are written in several formats is one such case. %
Accurate normalization matters even more in automated pipelines, built by a search algorithm or a language model
rather than an engineer~\citep{fan2026deepprep,qi2024cleanagent}.
When such a pipeline onboards a new source, often formatted differently~\citep{yang2021autopipeline}, its date formats
may be unspecified ahead of time, and the parser must handle whatever form arrives.
{\emergencystretch=1.5em\par}

When a text column holds datetimes in non-canonical surface forms, equality,
ordering, joins, and range predicates over the column can return incorrect
results until the values are correctly cast to a native datetime type. Database systems are only able to cast part of this
variety: given the column type, PostgreSQL correctly parses 52\% of 50 date and timestamp formats and DuckDB
36\%~\citep{vanrenen2026csv}. The algorithm of Wesley et al.\ infers one format per column, yet parses every value of only about 40\% of
31{,}546 date-named columns~\citep{wesley2018datescalars}, an upper bound, since a format that parses without error can still
misread a date.
{\emergencystretch=1.5em\par}

A parser can fail in one of two ways: it can falsely reject a valid value or misread it. A rejected value can raise an exception during the
load and leave the database only partially loaded~\citep{muhlbauer2013instantloading}.
Under a lenient cast such as \texttt{TRY\_CAST}, the value loads as a NULL, which no date-range predicate matches: the row is absent from every query that filters
on the date. A misread value is the more harmful failure, because the row remains in the table and nothing
signals the error: a dropped zone moves an
event by hours, a filled-in year by years, and the wrong moment enters every downstream computation, where such subtle errors
can be hard to detect~\citep{schelter2018deequ}.
MESSY DATETIMES measures, on values found verbatim on the web, both \emph{parsing} failures, the values a parser falsely rejects or misreads; and \emph{abstention} failures, the values without a complete date that a parser answers with a datetime anyway.

Ideally, a robust parser converts each surface form to ISO 8601 at ETL time~--- or, in an ELT pipeline, inside the
database, where existing systems also run analytics and model inference~\cite{hellerstein2012madlib,karanasos2020raven}~---
and declines a value that holds no complete date.

\subsection{Datetimes and their challenges}
\begin{table}[t]
\caption{Selected datetimes from MESSY DATETIMES, illustrating the surface-form variation found in the 2024-12 Web Data Commons~\citep{brinkmann2023wdcschemaorg}.
\emph{Failed}: the number of rule-based parser configurations, of 27, that misread or falsely reject the string.}
\label{tab:intro_examples}
\footnotesize
\begin{tabularx}{\columnwidth}{@{}p{0.485\columnwidth}>{\raggedright\arraybackslash}Xr@{}}
\toprule
\textbf{Datetime (verbatim)} & \textbf{Notable feature} & \textbf{Failed} \\
\midrule
{\wildtt 2020-09-24MSK03:28:37} & Zone between date and time & 27 \\   %
{\wildtt 11/23/2015 04:14:00 μ.μ.} & Month first; Greek PM & 27 \\   %
{\wildtt 27th agosto 2020 1:38 pm} & Ordinal, Romance month & 27 \\   %
{\wildtt sábado, 27 de febrero de 202115:53} & Year glued to the time & 27 \\   %
{\wildtt 2016-03-12T22:19:00--500} & Doubled sign, 3-digit offset & 27 \\   %
{\wildtt 5 мая, 2023 - 2:08 пп} & Cyrillic month, PM word & 25 \\   %
{\cjkfont 2014 年 2 月 17 日} & CJK date markers, spaced & 25 \\   %
{\wildtt domingo, julio 31, 2011} & Spanish, month first & 24 \\   %
{\cjkfont 2044/6/5 上午 12:00:00} & Chinese AM; 12 AM = 00:00 & 24 \\   %
{\wildtt Fri, 26 Mar 2021 10:12:52 -0800 PST} & Offset plus zone name & 22 \\   %
\bottomrule
\end{tabularx}
\end{table}

A datetime should consist of a date and, optionally, a time of day. Data systems expect datetimes in one of a few standard forms,
but the web holds over 13k patterns (Figure~\ref{fig:wild_hierarchy}; examples: Table~\ref{tab:intro_examples}).
These datetimes vary in the order and presence of their
components, their representation, locale and time zone.
Many rule-based parsers silently make up the missing part of a value without a complete date unless they are set to a
strict mode, which is off by default; even then, some values still receive a made-up date (Table~\ref{tab:intro_abstain}).

\begin{table}[!ht]
\caption{Verbatim web datetimes without a complete date: the expected answer is to abstain. Answers of the two strongest rule-based parsers on the parsing task, run with 18 October 2026, 09:00 as the current moment; in red, the part a parser made up. Even the strict setting reads the 12 of \texttt{12/2020} as both month and day, and \texttt{15 h} as 15 hours ago.}
\newcommand{\wildinv}[1]{\textcolor{red!80!black}{#1}}
\label{tab:intro_abstain}
\scriptsize
\setlength{\tabcolsep}{2.5pt}
\begin{tabularx}{\columnwidth}{@{}>{\raggedright\arraybackslash}p{0.2\columnwidth}>{\raggedright\arraybackslash}p{0.16\columnwidth}>{\raggedright\arraybackslash}p{0.25\columnwidth}>{\raggedright\arraybackslash}X@{}}
\toprule
\textbf{Value (verbatim)} & \textbf{Missing} & \textbf{dateparser, strict} & \textbf{dateutil, fuzzy} \\
\midrule
{\wildtt 12/2020} & Day & {\wildtt 2020-12-\wildinv{12}T00:00:00} & {\wildtt 2020-12-\wildinv{18}T00:00:00} \\
{\wildtt 15 h} & Date & {\wildtt \wildinv{2026-10-17T18:00:00}} & {\wildtt \wildinv{2026-10-18}T15:00:00} \\
{\wildtt 14:01} & Date & correctly refuses & {\wildtt \wildinv{2026-10-18}T14:01:00} \\
{\wildtt May-2023} & Day & correctly refuses & {\wildtt 2023-05-\wildinv{18}T00:00:00} \\
{\wildtt jeudi 10 octobre} & Year & correctly refuses & {\wildtt \wildinv{2026}-10-10T00:00:00} \\
{\wildtt 11 октября 13:05} & Year & correctly refuses & {\wildtt \wildinv{2026}-10-11T13:05:00} \\
\bottomrule
\end{tabularx}
\end{table}

\subsection{Contributions}
MESSY DATETIMES makes four contributions to the study of datetime normalization: a benchmark and three findings.

{\setlength{\emergencystretch}{1.5em}%
The first contribution is the benchmark corpus, which is used in this paper to score datetime parsing and abstention
on verbatim data values with validated labels. MESSY DATETIMES comprises the \wdcDistinctReadM{}m distinct
non-canonical datetime values of the 2024-12 Web Data Commons release~\citep{brinkmann2023wdcschemaorg}, each with its
number of occurrences. A container can rebuild all or part of the benchmark, from this or a later release.\footnote{\url{https://github.com/EdGaere/MessyDateTimes}}\par}

{\setlength{\emergencystretch}{1.5em}%
Before this evaluation, neither the accuracy of rule-based parsers on verbatim values nor the accuracy of
language models on the same values had been measured, and the performance and cost of combining the two were unknown.\par}

The first finding is the accuracy of rule-based parsers and the cost of increased accuracy.
A configuration is a parser with its options, or a language model with its prompt and reasoning setting. The evaluation
covers \wdcAllSystems{} configurations: \wdcConfigs{} of rule-based parsers and \wdcLlmSystems{} of language models. Of
the \the\numexpr\wdcOpenModels+\wdcPropModels\relax{} language models, \wdcOpenModels{} are open-weight and
\wdcPropModels{} proprietary. The paper's central result (Figure~\ref{fig:wild_latency}, Section~\ref{disc_latency}):
none of the \wdcConfigs{} rule-based configurations scores more than \wdcKneeBothParser\% over both tasks, and every
configuration with a higher score uses a language model, which incurs latency and/or API costs.
A language model's latency can be reduced in two ways. In a \emph{cascade}, a strict rule-based parser answers first
and passes the values it declines to the language model. For example, with dateparser in strict mode first and Claude
Haiku~5.5 on the declined values only, the cascade keeps nearly all of Haiku's accuracy at a third of its latency
(Section~\ref{results_cascade}). %
Alternatively, a Python parser written by a language model once per column reads
93.0\% of the held-out values of single-format columns, at a fraction of the latency per value
(Section~\ref{results_columns}).

The second finding is silent errors. Rule-based parsers fail in one of two ways, depending on design
(Table~\ref{tab:wild_error_classes}). Tolerant parsers, which answer most values without a complete date, often return a
wrong datetime without warning, mostly by giving a bare time of day a date, but also by misreading a complete date.
Strict parsers and database casts instead falsely reject many values, which then raise an exception or load as NULL.
Only one rule-based configuration keeps both its silent errors and its false rejections under 10\%: dateparser in strict mode. This
setting is off by default, yet it removes nearly all of dateparser's silent errors at no cost in parsing accuracy.

The third finding is dispersion. Accuracy varies widely across the configurations of general-purpose parsers, and more widely still across language models and their prompts; the accuracy of a small model, open or proprietary, depends strongly on the prompt.
Ingesting datetimes in ETL, where each value must be cast correctly, therefore requires a thorough evaluation of the
parser on the source's own values before deployment.

\section{Related Work}
\label{related_work}
Six lines of work bear on datetime normalization, the conversion of a
datetime from its written form to a canonical one. To the authors' knowledge, no benchmark scores datetime parsing on verbatim data
values with validated labels: existing tests use a fixed set of 50 formats~\citep{vanrenen2026csv}, rewrite dates into
21 formats to test reasoning~\citep{bhatia2025datefragments} or, as the authors' earlier benchmark, generate datetimes synthetically~\citep{gaere2025datetimenewbenchmarkmeasure}. %

\paragraph{The datetime normalization problem.}
Datetimes are written in many patterns. Counting only columns written in a single format, Wesley et al.\ find 744
distinct formats in user files~\citep{wesley2018datescalars}; columns that mix formats would add more. %
 Existing parsers correctly read only part of this variety: van Renen et al.\ test seven systems on 50 date and timestamp formats, the column type given to the databases;
PostgreSQL correctly parses the most (Section~\ref{intro_importance})~\citep{vanrenen2026csv}. %
 Parsing is also a measurable cost of loading: deserializing the dates of
TPC-H \texttt{lineitem} alone takes 9.1\% of a fast loader's cycles~\citep{muhlbauer2013instantloading}.
{\emergencystretch=1.5em\par}

\paragraph{Rule-based parsing solutions.}
Among
libraries, dateinfer returns the \texttt{strptime} format most of its examples
fit~\citep{starr2014dateinfer,starr2021hidateinfer}, pandas infers one from the first non-missing value and applies
it to every value~\citep{gorelli2022pdep4}, Polars infers formats close to ISO~8601 and a handful of others~\citep{polars2026readcsv}, and the DuckDB sniffer tries a fixed list of formats on a
sample of rows~\citep{holanda2023sniffer,duckdb2025autodetection}. Wesley et al.\ likewise infer one format per
column, from at most 32 distinct values~\citep{wesley2018datescalars}.

\paragraph{Language models that answer with data.}
Asked value by value, by prompting or fine-tuning, a language model returns the transformed data itself, and it
reaches the state of the art on entity matching, error detection and imputation~\citep{narayan2022foundation,
li2024tablegpt}. Date conversions appear only as a few tasks of the TDE transformation benchmark~\citep{he2018tde},
with no separate score. Each value costs a model call.

\paragraph{Language models that write programs.}
Whether a parser written once by a language model normalizes datetimes as accurately as the model asked value by value has not
been measured.
Such a program avoids the cost of one model call per value, and in data preparation it can match the model's own
quality, in extraction, cleaning and column
transformation~\citep{arora2023evaporate,wang2026tabclean,nobari2025tabulax}. DeepPrep, CleanAgent and EcoTable include a
datetime step in the pipelines they compose, but score only the pipeline as a
whole~\citep{fan2026deepprep,qi2024cleanagent,wang2026ecotable}.
DeepPrep's datetime operator takes only the target format and hands every value to \texttt{dateutil} with
\texttt{fuzzy=True}\footnote{\url{https://github.com/ruc-datalab/DeepPrep}, commit b4e64b0.}, with no hint of the
input format; that call reads only
\wdcDuFuzzyParse\% of the parsing task of MESSY DATETIMES correctly and returns a wrong or made-up datetime for 23.7\% of
the records (Tables~\ref{tab:intro_abstain} and~\ref{tab:wild_error_classes}). DataLoom's rules parse all 50 formats of
its authors' benchmark, but were written from the very values they were scored
on~\citep{vanrenen2024dataloom,vanrenen2026csv}.

\paragraph{Data cleaning.}
Datetimes are also under-researched in data cleaning. Error detection and repair
systems~\citep{li2012truthfinding,rekatsinas2017holoclean,mahdavi2019raha,mahdavi2020baran,song2021autovalidate}
and systems that learn a transformation by example or from user
actions~\citep{gulwani2011flashfill,he2018tde,kandel2011wrangler,raman2001potters,jin2019clx,jin2020autotransform}
handle datetimes within a larger task. They report only that task's score, with no details on the datetime performance.

\paragraph{Temporal taggers and temporal reasoning.}
Temporal taggers and temporal-reasoning benchmarks work on datetimes in running text or score reasoning over them; neither
scores the conversion of verbatim datetime values. Temporal taggers normalize time expressions in free text, often relative (\emph{last Tuesday}) and resolved
against a document creation time, where the original creation time is possibly no longer available. A column value comes with no sentence, no document and no anchor. HeidelTime~\citep{strotgen2010heideltime} and SUTime~\citep{chang2012sutime} normalize these expressions with
hand-written rules, to the TIMEX3 standard of the TempEval series~\citep{uzzaman2013tempeval3}.
The language-model literature tests temporal reasoning over
datetimes in a few near-canonical forms~\citep{wei2025time, chu-etal-2024-timebench, wang-zhao-2024-tram}, or
with dates rewritten into other forms~\citep{bhatia2025datefragments}.
{\emergencystretch=1.5em\par}

\section{Benchmark Construction}
\label{results_wild}

\paragraph{Objective.} The aim is to assess the robustness of parsers on datetime normalization, primarily in the
context of an ETL pipeline. When a contract fixes a source's date format, a parser for that one format suffices,
but must be configured ahead of time. When an automated pipeline onboards a new source (Section~\ref{introduction}), the format may be unspecified,
and any datetime surface form is a candidate for a date or timestamp column. The parser must then convert a value that
holds a complete date accurately, and decline one that does not.

\paragraph{Out of scope.} The benchmark tests normalization, not extraction: a datetime inside prose, behind a label, in
a URL, or beside other dates is discarded (Section~\ref{wild_filtering}), as are canonical ISO~8601 and epoch
timestamps, which require no normalization.
Nor does it test calendar conversion: a date in a non-Gregorian calendar is out of scope too.
Context is out of scope as well: a system receives the bare value, and the column name, adjacent cells and file
metadata are ignored. In the column-level experiments, a system also reads other values of the same column
(Section~\ref{systems_columns}).

\paragraph{Requirements.} The benchmark should therefore be a large corpus of datetime values spanning as many surface
forms as possible, weighted by occurrence, each with exactly one correct answer: a datetime in ISO~8601 form, or the
token \texttt{NONE} when the value holds no complete calendar date, in which case a system should abstain.

A value such as \texttt{04/05/2011} has two readings, 4~May or 5~April, and only its source knows which one it means;
a system that returns either one guesses. Such \emph{order-ambiguous} values are therefore excluded from both tasks
(Section~\ref{wild_filtering}). Section~\ref{results_ambiguous_dates} measures whether systems flag them and which order
they pick.

\paragraph{Construction.}
\label{wild_scan}
Benchmark construction begins with the full 2024-12 release of the Web Data Commons (WDC)
dataset~\citep{brinkmann2023wdcschemaorg}, which extracts structured annotations from the Common Crawl of October 2024~\citep{commoncrawl2024oct}.
Each value in WDC belongs to a schema.org \emph{property}, such as \texttt{datePublished}, and schema.org declares the
types each property expects: \texttt{datePublished} expects a Date or a DateTime. Although schema.org declares 78
properties with type Date, DateTime or Time, only 68 of them actually occur in WDC. These account for 5.06bn of the \wdcQuads{}bn N-Quads of the 50 class-specific subsets. Eight filters then leave \wdcRetainedM{}m records (Section~\ref{wild_filtering}), or \wdcDistinctReadM{}m distinct
non-canonical datetimes, which make up the benchmark's bronze tier.

\subsection{Record filtering}
\label{wild_filtering}
Eight filters are applied in sequence to the \wdcDateTypedBn{}bn date-typed N-Quads, each detailed in a paragraph
below and a row of Table~\ref{tab:wild_filtering}. Three of them are implemented partly or entirely with a large
language model (LLM), hereafter the \emph{filtering LLM}, because of the lexical complexity of the data (Section~\ref{wild_llm_filter}). Applying the first seven filters leaves \wdcRetainedM{}m N-Quads, or \emph{records} (hereafter the \emph{benchmark pool}, or
\emph{pool}). The last filter merges lexical duplicates, yielding \wdcDistinctReadM{}m distinct values, with frequencies retained. These are then labelled
to form the bronze tier (Section~\ref{wild_reference}). %

\paragraph{Canonical ISO 8601 or empty.} \wdcCanonicalBn{}bn records (\wdcCanonicalPct\%) are already canonical
ISO~8601 in its extended form. They need no normalization and are removed first, together with \wdcEmptyM{}m empty
values and missing-value tokens such as \texttt{null}, \texttt{n/a} or \texttt{0}. A canonical value must match a regular
expression as a whole, with each field in its range; the rule is in the repository, unit-tested and fuzz-tested. An error found
later wrongly removes 0.03\% of the records as canonical, mostly Persian dates. After this filter, \wdcNoncanonicalM{}m
non-canonical records remain.

\paragraph{Properties that hold no date.} Four properties are removed. Three are typed Time alone by schema.org, the
properties for opening hours, closing hours and cut-off times, so their values hold no date by design. The fourth,
merchant return days, admits a date, but in practice holds mostly a number of days. The bare times that remain come from properties that
admit a date, such as \texttt{datePublished}, where a parser must decline them.

\paragraph{Placeholder dates and epoch timestamps.} 16.7m records containing placeholder dates, typically a year 0000, 0001
or 1900 standing in for a missing date, or epoch numbers are dropped.

\begin{table}[ht]
\caption{WDC 2024-12 Record Filtering Summary. Benchmark generation starts with all 136.8bn records.
Filters were applied in the order
shown. \emph{\%}: the share of the date-typed records.}
\label{tab:wild_filtering}
\centering
\small
\begin{tabularx}{\columnwidth}{@{}Xrr@{}}
\toprule
\textbf{Description} & \textbf{Records} & \textbf{\%} \\
\midrule
Records of the 50 class-specific subsets (N-Quads) & 136.8bn & \\
\midrule
Containing schema.org/Date, DateTime or Time & 5,058,773,222 & 100.0 \\
\midrule
\multicolumn{3}{@{}l}{\textit{Records removed, in order of application:}} \\
\quad Canonical ISO 8601 or empty & 4,287,452,013 & 84.8 \\
\quad Properties that hold no date & 313,586,751 & 6.2 \\
\quad Placeholder dates and epoch timestamps & 16,660,243 & 0.3 \\
\quad Not a single Gregorian datetime & 19,612,753 & 0.4 \\
\quad Neither a date nor a time & 777,231 & 0.02 \\
\quad Near-canonical ISO 8601 & 166,815,308 & 3.3 \\
\quad Order-ambiguous numeric dates & 33,798,192 & 0.7 \\
\midrule
Total removed & 4,838,702,491 & 95.6 \\
\midrule
\textbf{Retained records, the \emph{benchmark pool}} & \textbf{220,070,731} & \textbf{4.4} \\
\midrule
\multicolumn{3}{@{}l}{\textit{Values of the pool, not records:}} \\
\quad Merged as lexical duplicates & 229,751 &  \\
\quad Distinct values (bronze tier) & 2,500,044 &  \\
\bottomrule
\end{tabularx}
\end{table}

\paragraph{Not a single Gregorian datetime.} The benchmark keeps a value only when it holds exactly one datetime, in the
Gregorian calendar; the filtering LLM decides this per format (Section~\ref{wild_llm_filter}). A datetime inside text,
such as {\wildtt Updated: September 22, 2024 — 4:46 pm}, would first need extracting, a task beyond the scope of this
benchmark; such values are discarded, as are URLs or code, several dates and relative times (\texttt{2 years ago}).
A date in another calendar would first need converting: the Persian {\wildtt 1402/11/10 9:22:37} is 30 January 2024,
the Thai {\thaifont กันยายน} {\wildtt 25, 2567} is 25 September 2024 and the Japanese {\cjkfont 皇紀2683年7月18日} is
18 July 2023. Such dates, \wdcNonGregorianM{}m records, mostly Persian and Thai, are discarded too.

\paragraph{Neither a date nor a time.} Values such as \texttt{+07:00}, \texttt{NaN-NaN-NaN} or \texttt{Array} carry
no date and no time; this step is also executed with the filtering LLM (Section~\ref{wild_llm_filter}).
What remains is every value
identified as a single datetime, complete or not: a time alone, or a month and year in a property typed Date, stays
with the label \texttt{NONE} (Section~\ref{wild_scoring}).

{\setlength{\emergencystretch}{3em}%
\paragraph{Near-canonical ISO 8601.} Values that differ from ISO~8601 in minor formatting variations only are removed, since a fixed
rewrite normalizes them: a space for the \texttt{T} (\texttt{2020-07-17 07:50}), an unpadded month, day or hour
(\texttt{2025-10-7}), the basic format (\texttt{20200717T075000}), a lower-case \texttt{t} or \texttt{z}, an offset
without colon, or a \texttt{\ UTC} suffix.
They are found in two steps: the filtering LLM first marks a format as canonical or near-canonical (Section~\ref{wild_llm_filter}),
then a regular expression confirms that it is one of the variants above. A format that is marked but not confirmed stays
in the pool: broken ISO~8601, such as {\wildtt 2023-03-07T15:27+3:00}, and year-first dates with \texttt{/} or
\texttt{.}, such as \texttt{2020/07/17}.\par}

{\setlength{\emergencystretch}{1.5em}%
\paragraph{Order-ambiguous numeric dates.} A value is \emph{order-ambiguous} when its three numbers, read as
year-month-day, day-month-year and month-day-year, give two or more valid calendar dates and nothing in the value
settles the order. For example, \texttt{03/04/2020} is ambiguous, as two readings are possible, 3 April and 4 March.
With two valid readings and no way to tell which one the source means, such values, \wdcOrderAmbiguousM{}m records or \wdcOrderAmbiguousOfPool\% of those the pool
would otherwise hold, are excluded from both tasks and evaluated separately in Section~\ref{results_ambiguous_dates}.\par}

\paragraph{Lexical duplicates.} Values identical once trimmed (Section~\ref{wild_pool}) merge into one value, which
keeps all their records.

\subsection{LLM inspection}
\label{wild_llm_filter}
The raw strings extracted from WDC are too diverse lexically for regular expressions alone. %
For this reason, a filtering
LLM is used; the limitations of this approach are discussed in
Section~\ref{limitations}. The LLM is Gemma~4 31B~\citep{gemmateam2026gemma4}, instruction-tuned and served with vLLM on
Google Cloud TPUs at temperature~0, chosen because it runs natively in bfloat16 on a single TPU v4-8 host
(Section~\ref{wild_cost}). The filtering LLM is used for the following two tasks.

\paragraph{Record filtering.} Three of the eight filters of Section~\ref{wild_filtering} (not a single Gregorian
datetime, neither a date nor a time, and near-canonical ISO~8601) are too complex for a mechanical or
regular-expression filter. For example, in ``Publié le 4 avril 2023'' the words ``Publié le'' are a label around the
date, whereas in ``4 de abril de 2023'' the word ``de'' is part of the date.

\paragraph{Classification.} The filtering LLM also infers whether a value's date is complete (day, month and year), partial
or absent: for example, {\wildtt jeudi 10 octobre 2024} is complete, {\wildtt May-2023} partial, and {\wildtt 14:01}
has no date. A partial or absent date places the format in a family of the abstention task (Section~\ref{wild_pool}).

\paragraph{Questionnaire.} The same ten questions are asked about each string sent to the filtering LLM. Instead of ten
different prompts, a fixed questionnaire of the ten questions is sent in one prompt; its answers are
used for the three filters and to classify the completeness of the date. The
questions ask whether the value is canonical or near-canonical ISO~8601; whether it holds text besides the datetime
(month and weekday names, AM/PM words, zone names and a date format's connector words do not count), sits in a URL or
code, or holds several dates or times, a relative expression or a non-Gregorian calendar; whether its date is
complete, partial or absent; whether it holds a time of day; and the language of its month and weekday names.

\paragraph{Heuristics.} For efficiency, the questionnaire is sent once per \emph{format}, not once per distinct value
(Figure~\ref{fig:wild_hierarchy}, Section~\ref{wild_pool}): the model reads the format's most frequent string, and its
answers apply to all of the format's values. %
Values of a format differ only in their digits, so the answers carry over:
{\wildtt 12 Dec 2019} and {\wildtt 29 Dec 2019} share the format {\wildtt 99 Dec 9999}, and both hold one complete date
with no surrounding text. Asked again through another string of the same format, Gemma gives the same answers to all
ten questions for 97.9\% of 1,999 formats. The calendar is the exception, as the year decides it.

\paragraph{Validation.} Overall, the filter is wrong on an estimated 2.6\% of the formats checked and 1.1\% of the records,
nearly all of them dropped rather than wrongly kept. In addition, Persian dates that share a format with Gregorian ones
were wrongly kept: an estimated 1.5\% of the pool. The LLM filter was checked three ways: by Gemma itself, by a second, frontier LLM and by the authors.
\emph{Self-consistency:} asked again on 1,999 formats\footnote{2,000 formats were drawn; one yielded no second string and was left out.}, but using a different record, Gemma took the same
keep-or-drop decision on 99.1\% of them. %
\emph{Second, frontier LLM:} Claude Opus~5.5 answered the same questionnaire on 1,000 formats, 500 drawn with probability
proportional to their records and 500 with equal probability, and agreed on \wdcFilterAgreeFmt\% of the formats and
\wdcFilterAgreeRec\% of the records. \emph{Authors:} every format Gemma kept but Claude would have dropped was judged by hand; those that should
have been removed from the benchmark make up an estimated \wdcOutScope\% of the records, at most
\wdcOutScopeHi\% at 95\% confidence. Conversely, the records Gemma dropped but Claude would have kept, \wdcCoverage\%, are
mostly values with a zone name: left out rather than mislabelled. One blind spot remains: a format such as {\wildtt 9999/99/99} holds both Gregorian and Persian dates, and the filter
and this check each read only one of its strings; an estimated 3.3m Persian dates (1.5\% of the pool) remain this way
(Section~\ref{limitations}).

\subsection{Grouping into formats and families}
\label{wild_pool}
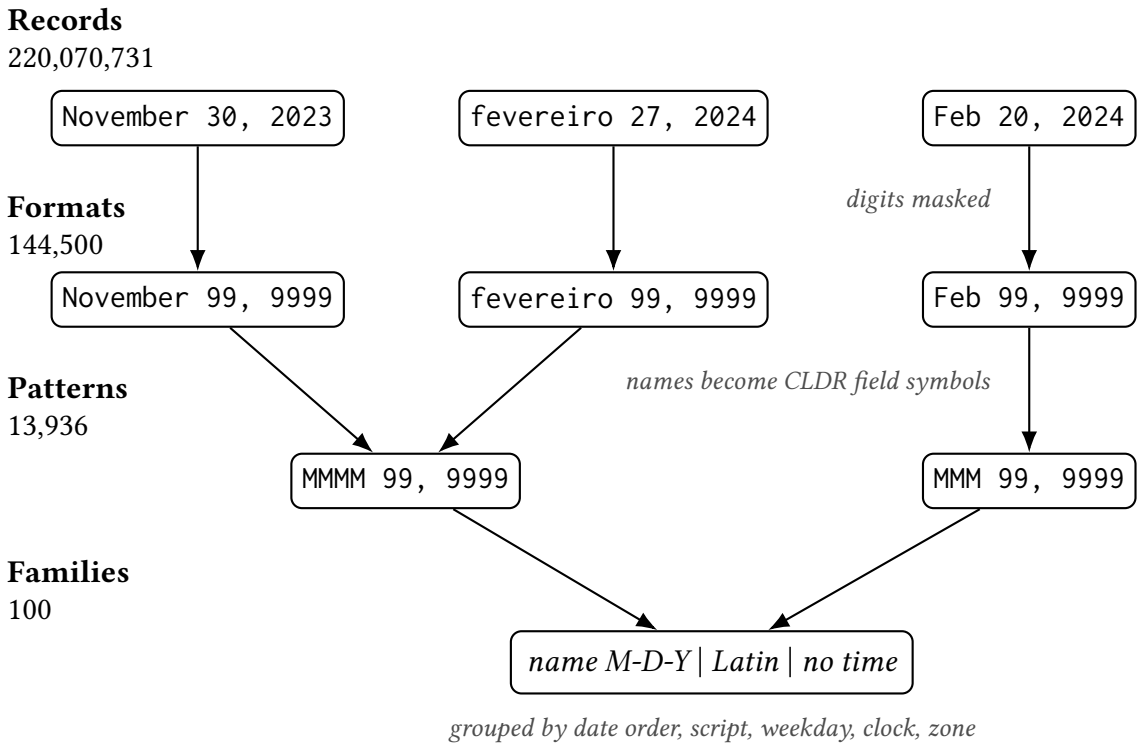
\begin{figure}[t]
\centering
\begin{tikzpicture}[
    box/.style={draw, rounded corners=2pt, inner sep=2pt, font=\ttfamily\scriptsize, minimum height=3.6mm},
    fam/.style={draw, rounded corners=2pt, inner sep=3pt, font=\itshape\scriptsize, align=center},
    head/.style={font=\bfseries\scriptsize, anchor=west, align=left, inner sep=1pt},
    arr/.style={-{Latex[length=1.4mm]}, thin},
    lab/.style={font=\tiny\itshape, anchor=east, align=right, text=black!70}]
  \node[head] at (-1.3,0.52)  {Records\\\normalfont\wdcRetained};
  \node[head] at (-1.3,-0.72) {Formats\\\normalfont\wdcFormats};
  \node[head] at (-1.3,-1.92) {Patterns\\\normalfont\wdcPatterns};
  \node[head] at (-1.3,-3.12) {Families\\\normalfont\wdcFamilies};
  \node[box] (r1) at (0,0)      {November 30, 2023};
  \node[box] (r3) at (2.75,0)   {fevereiro 27, 2024};
  \node[box] (r4) at (5.5,0)    {Feb 20, 2024};
  \node[box] (f1) at (0,-1.2)   {November 99, 9999};
  \node[box] (f2) at (2.75,-1.2) {fevereiro 99, 9999};
  \node[box] (f3) at (5.5,-1.2) {Feb 99, 9999};
  \node[box] (p1) at (1.375,-2.4) {MMMM 99, 9999};
  \node[box] (p2) at (5.5,-2.4) {MMM 99, 9999};
  \node[fam] (g1) at (3.4,-3.6) {name M-D-Y $\mid$ Latin $\mid$ no time};
  \foreach \a/\b in {r1/f1, r3/f2, r4/f3, f1/p1, f2/p1, f3/p2, p1/g1, p2/g1}
    \draw[arr] (\a) -- (\b);
  \node[lab] at (5.35,-0.55) {digits masked};
  \node[lab] at (5.35,-1.75) {names become CLDR field symbols};
  \node[lab, anchor=north, align=center] at (3.4,-3.85) {grouped by date order, script, weekday, clock, zone};
\end{tikzpicture}
\caption{From records to families: the four levels of the taxonomy, with real benchmark strings and the counts of
the benchmark pool.}
\label{fig:wild_hierarchy}
\end{figure}

The \wdcDistinctReadM{}m distinct values are grouped into formats, patterns and families
(Figure~\ref{fig:wild_hierarchy}) for two reasons: the samples are stratified by family in the experiments, and errors
are reported by family (Section~\ref{failure_analysis});
formats also allow heuristics at the LLM inspection stage (Section~\ref{wild_llm_filter}).

\paragraph{Strings.} Each of the pool's \wdcDistinctReadM{}m distinct strings is kept with its frequency, as published,
with no Unicode normalization (NFC, NFKC, NFKD), case
folding or transliteration: N-Quads escapes are decoded, a line break or tab inside a value stays as the characters
\texttt{\textbackslash n} or \texttt{\textbackslash t}, and spaces and such escapes at either end are trimmed. Every
system reads this trimmed string, with no further cleaning or format hint. Normalizing to NFC or NFKC would change only
\wdcNormParsePct\% of the records in the parsing task, and therefore has a minimal impact on the reported accuracy scores.

{\setlength{\emergencystretch}{1.5em}%
\paragraph{Records, formats, patterns and families.} The strings are grouped into a four-level taxonomy
(Figure~\ref{fig:wild_hierarchy}). The grouping only rewrites characters, by regular-expression
substitution: each digit becomes 9; month and weekday names, matched against those of every CLDR
locale, become MMMM or EEEE. For example, \texttt{November 30, 2023} becomes \texttt{MMMM 99, 9999}. The substitution
is purely mechanical: it neither knows nor decides which number is the day, the month or the year.\par}

\emph{Record.} One occurrence of a value on a web page, an N-Quad of the pool (Section~\ref{wild_filtering}).

\emph{Format.} Records that differ only in their digits 0--9 share a format: \texttt{November 30, 2023} and
\texttt{November 01, 2022} share the format \texttt{November 99, 9999}.

{\setlength{\emergencystretch}{3em}%
\emph{Pattern.} Formats that differ only in the language of their names, or in which month they name, share a pattern:
the English and the Portuguese month-day-year formats. Patterns also merge formats differing only in digits of another
script, which a format keeps as written, in the AM/PM word or in the zone abbreviation:
\mbox{\wildtt 2011-01-23 14:23:16 MSK} and \mbox{\wildtt 2024-06-26 10:28:05 CEST} are two formats of the pattern
\mbox{\wildtt 9999-99-99 99:99:99 z}.\par}

\emph{Family.} Patterns form a family when they share the layout of the date, the script of the names, the clock (none,
24-hour or 12-hour), and whether a weekday and a zone are present. For example, \mbox{\texttt{October 8, 2024}} and
\mbox{\texttt{Nov. 5, 2024}} differ in pattern but belong to the same family, \emph{name M-D-Y | Latin | no time}. The layout
comes from the digit groups alone: \texttt{19/07/26} is \emph{numeric short year}, whichever its order. The LLM
questionnaire (Section~\ref{wild_llm_filter}) tells whether a time is present and whether the date is complete; an
incomplete date goes to the family \emph{partial date} or \emph{no date}.
Table~\ref{tab:wild_families} shows the ten most frequent families.

\begin{table*}[t]
\caption{The 10 most frequent of the 100 datetime families, after filtering. \emph{Records}
count every N-Quad; \emph{Formats} are the distinct digit-masked formats of the family and
\emph{Patterns} the distinct patterns (names replaced by their CLDR field symbols~\citep{cldr47}, digits by 9). Examples are real
benchmark strings, verbatim, one per pattern.}
\label{tab:wild_families}
\footnotesize
\begin{tabular}{@{}llrrrrl@{}}
\toprule
\textbf{Datetime family} & \textbf{Task} & \textbf{Records} & \textbf{Share} & \textbf{Formats} & \textbf{Patterns} &
\textbf{Examples} \\
\midrule
\textit{name M-D-Y | Latin | no time} & parsing & 47,256,407 & 21.5\% & 5,422 & 375 & {\wildtt Oct 11, 2024}\enspace\textbullet\enspace {\wildtt October 8, 2024}\enspace\textbullet\enspace {\wildtt Nov. 5, 2024} \\
\textit{numeric year last | no time} & parsing & 26,974,786 & 12.3\% & 466 & 309 & {\wildtt 01/01/2025}\enspace\textbullet\enspace {\wildtt 03-16-2024}\enspace\textbullet\enspace {\wildtt 1/1/1997} \\
\textit{name M-D-Y | Latin | weekday | no time} & parsing & 24,259,941 & 11.0\% & 6,154 & 97 & {\wildtt Friday, Oct 29, 2021}\enspace\textbullet\enspace {\wildtt Friday, Oct 6, 2023}\enspace\textbullet\enspace {\wildtt Sat Nov 16 2019} \\
\textit{no date | 24h} & abstention & 18,338,526 & 8.3\% & 1,776 & 140 & {\wildtt 14:01}\enspace\textbullet\enspace {\wildtt 8:13}\enspace\textbullet\enspace {\wildtt 12:00 HRS} \\
\textit{name D-M-Y | Latin | no time} & parsing & 14,872,404 & 6.8\% & 8,222 & 617 & {\wildtt 14 October 2024}\enspace\textbullet\enspace {\wildtt 1 Nov 2024}\enspace\textbullet\enspace {\wildtt 30 de septiembre de 2024} \\
\textit{no date | 12h} & abstention & 14,536,254 & 6.6\% & 3,138 & 56 & {\wildtt 11:10 AM}\enspace\textbullet\enspace {\wildtt 9:27 AM}\enspace\textbullet\enspace {\wildtt 1:01PM} \\
\textit{numeric year last | 12h} & parsing & 11,634,467 & 5.3\% & 1,004 & 236 & {\wildtt 31/12/2020 12:00 AM}\enspace\textbullet\enspace {\wildtt 16-10-2024T7:42 PM}\enspace\textbullet\enspace {\wildtt 2/25/2015 8:27 PM} \\
\textit{broken ISO | 24h | zone} & parsing & 11,420,984 & 5.2\% & 681 & 635 & {\wildtt 2024-09-25T15:37 +06+0600}\enspace\textbullet\enspace {\wildtt 2013-06-04T17:25:07+09:00;} \\
\textit{numeric Y-M-D | no time} & parsing & 10,147,209 & 4.6\% & 974 & 275 & {\wildtt 2024.11.22}\enspace\textbullet\enspace {\wildtt 2020/9/27}\enspace\textbullet\enspace {\wildtt 2021/1/1} \\
\textit{numeric Y-M-D | 24h} & parsing & 9,600,121 & 4.4\% & 12,496 & 327 & {\wildtt 2033.03.04 23:54:12}\enspace\textbullet\enspace {\wildtt 2030/12/31T00:00}\enspace\textbullet\enspace {\wildtt 2023-10-24, 11:56} \\
\midrule
All 100 datetime families & & 220,070,731 & 100\% & 144,500 & 13,936 & \\
\bottomrule
\end{tabular}
\end{table*}

\subsection{Labelling and validation}
\label{wild_reference}
The target label is the datetime in ISO~8601 form, or \texttt{NONE} if the value holds no complete calendar date, on
which a system should abstain. Each value of the benchmark thus becomes a pair (surface form, label).

\paragraph{Challenges in large-scale datetime labelling.} Labelling datetimes exactly is difficult: the formats are
too varied for rules and regular expressions to label them, and the values too many to label by hand. Ideally, the label would be read
directly from each WDC record, since schema.org prescribes an ISO~8601 value alongside the natural
representation\footnote{\url{https://schema.org/docs/gs.html\#advanced_dates}}.
However, in a probe of 0.5\% of the corpus, only 15.6\% of the non-canonical records have an ISO~8601 value for the same property on their
page; where they do, it serves as an independent check of the labels.
The labels of MESSY DATETIMES are therefore written by a language model, then validated, automatically and manually, to different depths.
An estimated \wdcDoubtSilver\% of the records have a label in doubt in the gold and silver tiers, and \wdcDoubtBronze\% in the
bronze tier (Table~\ref{tab:wild_label_error} and \emph{Label error estimate}, below).

\paragraph{Benchmark tiers.} Only a small sample can be checked by hand, so the benchmark comes in three tiers: the
smaller the tier, the more thorough the check. All three tiers are labelled the same way, by Gemma~4 31B; the silver tier
adds a second LLM for the suspect labels, and the gold tier a check of every label by hand. The tiers are bronze (\wdcDistinctReadM{}m values), silver (\wdcSilverK)
and gold (1k). All experiments are run on the silver tier or a subset of it, with two exceptions: the columns of the
column-level systems are drawn from the bronze tier (Section~\ref{wild_columns}), and the contamination check runs on
rewritten strings (Section~\ref{results_contamination}).

\paragraph{Label generation.} Gemma~4 31B labels each of the \wdcDistinctReadM{}m distinct values, one at a time, with
its language tag if present, under fixed instructions with four rules: a zone abbreviation becomes its offset, with the
time unchanged (\texttt{CET} is \texttt{+01:00}); 12~AM is read as 00; a two-digit year 00--69 is read as 2000--2069;
and a malformed value gets a datetime only if it has exactly one plausible reading, as in \texttt{2022-03-2OT09:30},
with the letter O for a zero, labelled \texttt{2022-03-20T09:30}. With each label, Gemma also states whether it had to
guess, for instance because of an ambiguous zone abbreviation, an unclear field order or a malformed part.
Where Gemma gives no valid answer, for 0.1\% of the strings, mostly broken templates that it copies back, Claude Opus~5.5
labels the string under the same instructions.

\paragraph{Labelling conventions.} Some values admit more than one defensible ISO~8601 answer, yet the benchmark
needs exactly one reference per value. For example, \texttt{03/15/45} can be \texttt{1945-03-15} or
\texttt{2045-03-15}; the benchmark's own rule for two-digit years (\emph{Label generation}, above) labels it
\texttt{2045-03-15}.
For zones, the references follow a public standard, RFC~3339~\citep{klyne2002rfc3339},
rather than a rule set for this benchmark. In RFC~3339, an offset belongs to the time of day, not to the date. A date
with a zone but no time, such as \texttt{March 22, 2023 IST}, is therefore labelled \texttt{2023-03-22}: midnight in
that zone would invent a time the string does not give (Section~\ref{wild_scoring}).

\paragraph{Corrupted inputs.}
\label{wild_hard_labels}
Some values, kept verbatim, appear to have been mangled by a broken
template or a typing slip; their silver label then rests on a stated convention. A value with a complete date but an
incomplete time, such as \texttt{2024-10-30CET00:Oct}, is labelled with the date alone, \texttt{2024-10-30}.
Such values represent
\wdcHardShare\% of the pool's records, most of them one template that prints the hour twice.

\paragraph{Bronze tier.} The bronze tier holds every distinct string of the pool, \wdcDistinctReadM{}m in all, each with
its label from \emph{Label generation}, or \texttt{NONE}, and its uncertainty flag. Two steps then correct the labels: a
string also in the silver or gold tier takes the label of that tier, and the conventions above are applied by rule, both
the RFC~3339 zones and the corrupted inputs, such as the hour printed twice. For the other 98.2\% of the bronze records,
Gemma's label stands as it is, with no further check.

\paragraph{Silver tier.} The silver tier contains \wdcSilverK{} strings, sampled from the bronze tier, stratified by
family (Section~\ref{wild_samples}). A control set of \wdcControlStrings{} near-canonical values from outside the pool is
added, as an easy floor that checks the evaluation harness on trivial cases. A Gemma label is \emph{suspect} when Gemma
states that it had to guess (\emph{uncertain}), or when none of the rule-based configurations then available gives the
same datetime (\emph{contested}). These suspect labels cover 4.0\% of the silver records. Claude Opus~5.5, the frontier
LLM of Section~\ref{wild_llm_filter}, labels each suspect string anew, with the same instructions and language tag as
Gemma but without Gemma's label, and its label becomes the reference. It changed the label for \wdcRefChangedOccPct\% of
the records, and an estimated \wdcDoubtSilver\% of the silver records keep a label in doubt (Table~\ref{tab:wild_label_error}).

\paragraph{Gold tier.} The gold tier holds 1,000 strings drawn at random from the silver tier. The authors checked each
label by hand, with the current label in view (Table~\ref{tab:wild_label_error}). The silver label was corrected for
\wdcGoldErrOcc\% of the records, and Gemma's initial label differed from the hand-checked one for \wdcGemmaErrOcc\%,
mostly on rare, mangled strings. The authors also corrected \wdcHandOutsideGoldWord{} other silver labels, which they
noticed while examining the labels of Claude Opus~5.5; these strings are not part of the gold tier.

\begin{table}[h]
\centering
\caption{Label error estimate by tier, in \% of the pool's records. Bronze labels are Gemma's; silver labels add
Claude's second reading of the suspect strings. The gold tier is checked by hand with no further check, so it has
no estimate (--).}
\label{tab:wild_label_error}
\footnotesize
\begin{tabular}{@{}lrrr@{}}
\toprule
 & \textbf{Gold} & \textbf{Silver} & \textbf{Bronze} \\
\midrule
Wrong label & -- & \wdcGoldErrOcc & \wdcGemmaErrOcc \\
Convention label & \wdcHardShare & \wdcHardShare & \wdcHardShare \\
Out of scope & \wdcOutScope & \wdcOutScope & \wdcOutScope \\
\midrule
\textbf{Labels in doubt (\%)} & \wdcDoubtSilver & \wdcDoubtSilver & \wdcDoubtBronze \\
\bottomrule
\end{tabular}
\end{table}

\paragraph{Label error estimate.} The labels in doubt are an estimated \wdcDoubtSilver\% of the pool's records in the
gold and silver tiers and \wdcDoubtBronze\% in the bronze tier (Table~\ref{tab:wild_label_error}). A label is in doubt
when it is wrong, when it rests on a convention (\emph{Corrupted inputs}), or when its record is out of scope.
Convention is the largest source: a stated rule fixes the label of a mangled value. The estimate leaves out the Persian
dates that the filters missed (1.5\% of the pool, Section~\ref{limitations}).

Where a record of the probe above has an ISO~8601 value, that value names the same day as the final
label (Gemma's, or Claude Opus~5.5's where it labelled the string anew) in three of four records compared. Where the days differ,
the authors checked each string by hand: the ISO value was another date of the page, a placeholder such as
\texttt{2025-12-31}, or the same day shifted by a time zone or a publication time. The check found no label with a wrong date.
{\emergencystretch=1.5em\par}

\subsection{Descriptives and biases}
\label{wild_descriptives}

The benchmark is heavily biased towards the contemporary era and Latin scripts, and towards the timestamps of
content-management systems; the artefact README gives the full descriptives\footnote{\url{https://github.com/EdGaere/MessyDateTimes/tree/main/artifact\#descriptives-of-the-sampled-strings-and-of-the-pool}}. 98.5\% of the labels of the sampled strings lie between 2006 and 2026, the median in
2022. Cyrillic, CJK, Greek,
Arabic and the Indic scripts together hold 2.5\% of the records but 26\% of the formats.
Month or weekday names that are not English, from more than 60 languages, appear in 7.5\% of the records.

\paragraph{Complete dates.} After the eight filtering steps (Section~\ref{wild_filtering}), 94.3\% of the bronze tier's
distinct values belong to a family of complete dates (84\% of the records), used for the parsing task. The others (16\%
of the records) remain incomplete by design: they serve the abstention task, where a parser must decline them.

{\setlength{\emergencystretch}{1.5em}%
\paragraph{From web values to ETL tables.} The benchmark's values come from web pages, but its primary context is an
ETL pipeline, not necessarily web data. A coverage check therefore tests whether public CSV files hold the same kinds of dates.
Of 253,571 public CSV files (Common Crawl, GitTables~\citep{hulsebos2023gittables}, data.europa.eu and
opendata.swiss), the 52,741 with a date-like column name were kept, and the eight filters from
Section~\ref{wild_filtering} were applied to those columns. Values remain from \covTabSources{} sources. Of all CSV datetimes
after filtering, 97.5\% follow one of the web pool's patterns. Averaged over the sources, the share is \covTabPattern\%.
For CSV data, the relevant part of the benchmark is the 470 patterns that the CSV files share with the web pool. They
hold 72.5\% of the pool's records, and thus of the benchmark's weight.
However, the CSV files revealed 266 additional patterns that the pool does not cover, with 0.8\% of the CSV
datetimes:
spreadsheet abbreviations such as \texttt{Jul-03-19}, underscore dates such as \texttt{2013\_06\_18}, and slash dates
with a short offset such as \texttt{1975/01/01 00:00:00+00}.
These patterns are not in the
benchmark; adding them is deferred to future work (Section~\ref{limitations}). The remaining 1.7\% are values in new
formats that the filtering LLM did not judge.\par}

\section{Experimental Setup}
\label{systems}
\subsection{Experiment sample}
\label{wild_samples}
Systems are scored on the silver tier (\wdcSilverStrings{} datetimes). In order to score every family, the rare ones
too, while keeping their real mix of formats, the datetimes are stratified by family: a plain random sample of the
web's records would come almost entirely from a few large families and leave the rest with a handful of strings. From
each family, up to 40 formats are drawn without replacement in proportion to their occurrences, then up to three
distinct datetimes per format, so the sample covers many formats rather than many copies of one. The draw is seeded
for reproducibility. \wdcControlStrings{} near-canonical ISO~8601 values (\wdcControlShare\%) are
drawn alongside as a control set, an easy floor: dateparser in strict mode reads \wdcControlStrict\% of it correctly.
Of the \wdcSilverStrings{} strings, \wdcCascRows{} are scored: the control set is scored apart, and \wdcSilverNotScored{}
strings are left out, mostly order-ambiguous dates that the seventh filter missed, such as \texttt{31/12/21} with its
two-digit year.
Each system receives the value alone: no language tag, column name, adjacent cell or file metadata. The column-level
systems also read other values of the same column (Section~\ref{systems_columns}).

\subsection{Rule-based parsers}
\label{systems_parsers}

The benchmark scores \wdcRuleParsers{} open-source rule-based datetime parsers across \wdcConfigs{} configurations
(Table~\ref{tab:wild_error_classes}: systems, versions and configurations). Each system runs in its default
configuration and nine also in one or more variants, such as \texttt{dateparser} in strict mode and \texttt{dateutil} in fuzzy mode.
Six of the parsers are \emph{fixed-format readers}: their documentation says they expect a value in one stated or
standard format. These are \texttt{java.time}, DuckDB, MySQL, SQLite, Polars and the JavaScript \texttt{Date}
constructor. The other ten are \emph{general-purpose parsers}: their documentation says they read dates written in any form, without being
given a format.

\subsection{Language models}
\label{systems_llms}

\paragraph{Models.} Twelve open instruction-tuned models~\citep{gemmateam2025gemma3,meta2024llama32,abouelenin2025phi4mini,yang2025qwen3,benallal2025smollm2,tii2024falcon3,olmo2024olmo2} from 0.6B to 14B parameters run under vLLM~0.16~\citep{kwon2023vllm} with greedy
decoding (hardware: Section~\ref{wild_cost}). The Qwen3 models run with thinking on and off, except the largest,
Qwen3~14B, with thinking off only (Table~\ref{tab:wild_error_classes}).
Three proprietary models run through their vendors' APIs with default settings: Claude Haiku 5.5, GPT-5.4 mini and
GPT-5.4 nano. The runs took place between 21 October and 1 December 2026; the artefact lists the exact API identifiers.
Claude Haiku 5.5 reasons before it answers and accepts no temperature setting.

\paragraph{Prompts.} Each model is tested with eight different prompts, to measure prompt sensitivity; results
report, for each model, the prompt with the highest accuracy on both parsing and abstaining (Both).
The prompts differ in the level of detail of the instructions given to the model. For example, the two direct prompts
only ask for ISO~8601, such as \texttt{Convert the following datetime to ISO-8601 format: "<value>"}, and do not
instruct or hint about values without a complete date. The other six prompts state the output conventions
(Section~\ref{wild_reference}) in increasing detail, with worked examples (few-shot) or with step-by-step reasoning
(chain of thought, CoT). The container gives every model's settings and every prompt verbatim (Artifact, after
the Conclusion).

\paragraph{Prompt selection.}\label{llm_subsample} Each language model is evaluated on the silver tier. %
However, the best prompt per model must be selected, and the selection should not be done on the same values as the evaluation.

For the language models, the silver tier is therefore split into two parts, like the validation and test sets of machine learning. %
The
prompt-selection set (2,389 strings, stratified by family) is used to select each model's best prompt; the model is then scored on the test set (\wdcOutsideStrings{} strings).
Table~\ref{tab:wild_error_classes} shows, for each model, the score of the best prompt on the test set; the container
lists the selected prompts (Table~\ref{tab:container}). Because parsers do not need a prompt selection process, they are scored
on all \wdcCascRows{} strings; on the test set alone, no parser's score changes by more than \wdcParserMove\%.
In future work, the selection of the optimal configuration per parser could follow the same methodology as for the language models.

\paragraph{Processing the LLM's response.} An LLM may think aloud and mention several dates before it concludes. The
step-by-step prompts therefore ask it to end its response with the marker \mbox{\texttt{Answer:}} and the datetime.
Only the text after the last marker is scored. If the model omits the marker, the last ISO~8601 datetime or \texttt{NONE} in the response is scored;
a response with neither counts as \texttt{NONE}. The scoring itself is the same as for the parsers (Section~\ref{wild_scoring}).

\subsection{Cascades}
\label{systems_cascade}
A cascade is a two-stage system: a rule-based parser followed by a language model. The parser reads every value
first; when it returns \texttt{None} or raises an exception, the value is passed on to the language model. The parser gives no
answer either when it fails to read a date or when there is no complete date to read.

Eight cascades are tested (Table~\ref{tab:wild_cascade}): two parsers, each followed by one of two language models,
each model with one of two prompts. The parsers are dateparser, the best rule-based parser, in its two settings:
strict, which returns \texttt{None} for a value missing its day, month or year, and default, which fills in the
missing parts. The models are Qwen3~4B with thinking off, the open model with the highest parsing score, and Claude
Haiku~5.5, the language model with the highest score over both tasks. The prompts are a direct prompt and the
conventions prompt, the direct prompt with the conventions added.

The latency of a cascade is the parser's time plus the model's time on the values passed on.

\subsection{Column-level experiments}
\label{systems_columns}
\label{wild_columns}
Every system so far reads one value at a time. An ETL job, however, may benefit from reading a whole column:
the values of a column usually share a format, which a system can work out once and then apply to every value at a
small cost. This paper tests two different approaches.

\paragraph{A language model writes a parser.} A language model, Claude Haiku~5.5 or Qwen3-Coder
30B-A3B~\citep{yang2025qwen3}, reads $N$ values of a column in its context window and writes a Python function for the
column. As a program, the function can clean a value before reading it. The language model
is called once per column; its function then reads every value.

\paragraph{A rule-based parser infers a format.} A rule-based parser with inference capability (pandas, Polars, DuckDB,
lubridate or hi-dateinfer) infers one format from the same $N$ values, such as \texttt{\%d/\%m/\%Y}, and applies it to
every value. A value in another format receives no datetime.

\paragraph{Sample.}
A real column may hold millions of values, more than a context window holds, but a sample is assumed to be enough to work its format
out: a system is therefore shown $N$ = 1, 10, 100 or 1,000 values of a column, and the Python function it writes, or the format it infers, is scored on up to
100 other values of the same column, which it has not seen. As this experiment needs more values per format than the
silver tier holds, its 114 columns, of one format each, are drawn from the bronze tier.

\subsection{Two tasks: parsing and abstaining}
\label{wild_tasks}
The benchmark has two tasks, scored apart.
\emph{Parsing} is the normalization of a value from its surface form to ISO~8601. \emph{Abstention}
is declining a value without a complete calendar date, such as a time alone, which a DATE or TIMESTAMP column cannot
hold. Each family is assigned to one of the two tasks: to parsing if more than half of its records hold a complete date,
and to abstention otherwise. A parsing family can therefore hold a few values without a complete date, and an abstention
family a few values with one. This is why the \emph{No answer} baseline of Table~\ref{tab:wild_error_classes} scores
0.3\% on parsing and 99.5\% on abstention. Parsing covers 84\% of the records and abstention 16\%.
Bare times, which a simple rule can spot, make up \wdcAbstBareShare\% of the abstention records. Yet
\wdcAbstLowWord{} of the \wdcConfigs{} rule-based configurations get less than 10\% of the records right on this task.
The headline metric is \emph{Both}, the share of the records answered correctly over both tasks.

\subsection{Scoring}
\label{wild_scoring}

A format
that occurs a million times on the web should count a million times. The silver tier, however, is stratified
by family, so rare formats take up far more of it than of the pool. The scores undo the stratification: each format
and each family is weighted back to its share of the pool's records (Horvitz--Thompson weights). The 95\%
intervals come from 2,000 bootstrap replicates, resampling formats within each family.
A comparator built on two regular expressions scores each answer in two steps: locating the datetime within the answer, and then evaluating it for correctness.

\paragraph{Locating the datetime.} A first unit- and fuzz-tested regex finds every datetime of the answer written in ISO~8601, with some flexibility to account for
practical variations (a \texttt{T} or a space before the time, unpadded fields, a fraction of a second, an offset). All
matches are returned, not just the first.
In practice this changes no conclusion of this paper: \wdcMultiPct\% of the parsing answers hold more than one datetime. %

\paragraph{Correctness.} A second unit- and fuzz-tested regex splits each matched datetime into its fields. The answer is correct if one of the datetimes found matches the
reference. Year, month, day, hour, minute and second are always compared, a missing time part counting as zero:
\texttt{12:34} equals \texttt{12:34:00}, and a date-only reference stands for midnight, which is what a library
returns for a date. A fraction of a second
counts only if the reference shows one, and then as written; a time zone counts only if the reference has one: the answer
must then carry a time zone too and name the same moment; when the reference has none, a zone in the answer is ignored and the other fields are compared as written. Scored on the date and time of day
alone, without the time zone, the five best language models of Table~\ref{tab:wild_error_classes} stay the five best, and dateparser in strict mode remains the best
rule-based configuration.

\paragraph{Abstaining.} A system abstains when its answer holds no ISO~8601 datetime with a date: a parser that raises
an error or returns nothing; a language model that answers \texttt{NONE}, as the prompts with the conventions ask; and
any other answer without such a datetime, such as an apology or a time alone (\texttt{14:01:00}). An abstention is
correct for a \texttt{NONE} reference and incorrect otherwise.

\begin{table}[t]
\centering
\caption{Accuracy (\%) by configuration, sorted by \emph{Both}, the accuracy over the parsing (\emph{Pars.}) and abstention
(\emph{Abst.}) tasks. $\pm$: half the width of the 95\% interval. The wrong answers are of two kinds. \emph{Silent err.}: a datetime is
returned, and it is wrong. \emph{False rej.}: no datetime is returned for a value that holds a complete date.
\emph{ms}: mean latency per value. A language model is shown with its best prompt of eight. \emph{No answer}: a
baseline that returns nothing for every value. Bold: the best score of each accuracy column. Language models are scored on the test set, parsers on all
scored strings (Section~\ref{systems_llms}).}
\label{tab:wild_error_classes}
\scriptsize
\setlength{\tabcolsep}{2.5pt}
\renewcommand{\arraystretch}{0.92}
\begin{tabular}{@{}lrrrrrr@{}}
\toprule
\textbf{Configuration} & \textbf{Both} & \textbf{Pars.} & \textbf{Abst.} & \textbf{Silent err.} & \textbf{False rej.} & \textbf{ms} \\
\midrule
Claude Haiku 5.5, API & $\mathbf{99.3}_{\pm 1.1}$ & \textbf{99.2} & 99.9 & 0.6 & 0.0 & 1,930 \\
GPT-5.4 mini, API & $98.7_{\pm 1.0}$ & 98.6 & 99.5 & 0.3 & 1.0 & 999 \\
Qwen3 4B, thinking on & $97.9_{\pm 1.4}$ & 97.5 & \textbf{100.0} & 1.7 & 0.4 & 7,754 \\
Qwen3 14B, thinking off & $97.7_{\pm 2.1}$ & 97.4 & 99.4 & 1.5 & 0.8 & 718 \\
Qwen3 4B, thinking off & $97.3_{\pm 2.5}$ & 98.6 & 90.5 & 2.4 & 0.3 & 221 \\
GPT-5.4 nano, API & $96.9_{\pm 1.4}$ & 96.4 & 99.4 & 0.6 & 2.5 & 1,020 \\
Llama 3.2 3B & $94.0_{\pm 2.4}$ & 97.7 & 74.9 & 5.9 & 0.1 & 113 \\
Gemma 3 4B & $94.0_{\pm 2.8}$ & 94.2 & 92.7 & 4.7 & 1.3 & 1,303 \\
Qwen3 1.7B, thinking on & $94.0_{\pm 2.8}$ & 93.0 & 99.4 & 3.8 & 2.2 & 3,331 \\
Phi-4 Mini & $93.3_{\pm 4.1}$ & 94.5 & 87.0 & 3.6 & 3.1 & 190 \\
dateparser 1.4.1, strict & $91.4_{\pm 2.4}$ & 90.0 & 99.2 & 0.4 & 8.2 & 16 \\
Falcon3 3B & $88.7_{\pm 4.3}$ & 87.6 & 94.8 & 3.5 & 7.8 & 1,314 \\
Qwen3 0.6B, thinking off & $84.4_{\pm 3.9}$ & 82.0 & 96.9 & 12.7 & 2.9 & 86 \\
Qwen3 0.6B, thinking on & $82.0_{\pm 4.2}$ & 82.5 & 79.2 & 14.7 & 3.3 & 1,241 \\
SmolLM2 1.7B & $79.4_{\pm 3.9}$ & 91.0 & 18.0 & 20.0 & 0.6 & 103 \\
Qwen3 1.7B, thinking off & $79.2_{\pm 6.2}$ & 75.5 & 98.8 & 10.4 & 10.4 & 709 \\
PostgreSQL 18.6, MDY & $78.5_{\pm 5.3}$ & 74.5 & 99.5 & 1.2 & 20.4 & 0.10 \\
Llama 3.2 1B & $78.4_{\pm 2.3}$ & 92.8 & 2.2 & 21.1 & 0.6 & 59 \\
PostgreSQL 18.6, DMY & $78.1_{\pm 4.4}$ & 74.1 & 99.5 & 1.2 & 20.7 & 0.10 \\
dateparser 1.4.1 & $75.8_{\pm 2.4}$ & 89.9 & 1.1 & 16.0 & 8.1 & 8.2 \\
Gemma 3 1B & $74.8_{\pm 3.9}$ & 83.4 & 29.3 & 24.9 & 0.3 & 68 \\
Date.parse, Node 24 & $74.8_{\pm 5.1}$ & 70.8 & 96.2 & 0.8 & 24.4 & 0.001 \\
SUTime 4.5.7 & $73.4_{\pm 5.1}$ & 68.5 & 99.5 & 5.1 & 21.5 & 2.8 \\
dateutil 2.9.0, fuzzy & $72.0_{\pm 2.9}$ & 85.5 & 0.5 & 23.7 & 4.4 & 0.03 \\
dateutil 2.9.0, fuzzy, best effort & $72.0_{\pm 2.9}$ & 85.5 & 0.4 & 23.7 & 4.4 & 0.05 \\
pandas 3.1.1 & $71.5_{\pm 4.2}$ & 83.7 & 6.9 & 16.2 & 12.3 & 0.22 \\
chrono-node 2.10.1 & $71.3_{\pm 4.5}$ & 84.0 & 4.1 & 20.5 & 8.2 & 0.03 \\
dateutil 2.9.0 & $71.1_{\pm 3.4}$ & 83.7 & 4.6 & 17.5 & 11.4 & 0.03 \\
dateutil 2.9.0, best effort & $71.1_{\pm 3.3}$ & 83.7 & 4.5 & 17.5 & 11.4 & 0.05 \\
OLMo 2 1B & $67.5_{\pm 8.0}$ & 64.2 & 84.8 & 13.6 & 18.9 & 52 \\
pandas 3.1.1, dayfirst & $65.7_{\pm 3.6}$ & 76.9 & 6.8 & 21.9 & 12.3 & 0.22 \\
Natty 0.13 & $62.9_{\pm 5.8}$ & 74.7 & 1.0 & 31.4 & 5.7 & 0.43 \\
SUTime 4.5.7, doc.\ time & $58.9_{\pm 5.7}$ & 68.7 & 7.2 & 21.2 & 19.9 & 2.9 \\
HeidelTime 2.2.1 & $56.6_{\pm 5.7}$ & 48.4 & 99.5 & 4.6 & 38.8 & 2.1 \\
DataPrep 0.4.4 & $55.5_{\pm 5.3}$ & 64.3 & 8.6 & 18.9 & 25.6 & 19 \\
fuzzydate 0.7.0 & $48.1_{\pm 6.9}$ & 50.7 & 34.4 & 10.4 & 41.5 & 0.03 \\
Polars 2.1.0 & $33.6_{\pm 4.2}$ & 21.2 & 99.5 & 0.0 & 66.3 & 0.02 \\
MySQL 8.4.11, CAST & $24.4_{\pm 2.5}$ & 10.2 & 99.4 & 7.2 & 68.4 & 0.08 \\
MySQL 8.4.11, CAST, strict & $24.3_{\pm 2.4}$ & 10.1 & 99.5 & 1.5 & 74.2 & 0.09 \\
DuckDB 1.4.4, TRY\_CAST & $22.9_{\pm 3.9}$ & 8.4 & 99.5 & 0.2 & 77.0 & 0.26 \\
DuckDB 1.4.4, try\_strptime & $19.1_{\pm 1.3}$ & 3.9 & 99.5 & 0.0 & 80.9 & 2.2 \\
java.time 21, 25 patterns & $18.9_{\pm 1.3}$ & 3.6 & 99.5 & 0.0 & 81.1 & 0.08 \\
java.time 21, ISO & $16.0_{\pm 0.2}$ & 0.3 & 99.5 & 0.0 & 84.0 & 0.010 \\
\emph{No answer} & $16.0_{\pm 0.2}$ & 0.3 & 99.5 & 0.0 & 84.0 & -- \\
SQLite 3.54.1, datetime() & $8.5_{\pm 3.9}$ & 0.5 & 51.1 & 7.7 & 83.8 & 0.001 \\
SQLite 3.54.1, datetime(), auto & $8.5_{\pm 3.9}$ & 0.5 & 51.1 & 7.7 & 83.8 & 0.001 \\
\bottomrule
\end{tabular}
\end{table}

\begin{figure}[!t]
\centering
\begin{tikzpicture}
\begin{axis}[scale only axis, width=0.80\columnwidth, height=0.54\columnwidth, xmode=log, xmin=0.0003, xmax=20000, ymode=log, ymin=0.1, ymax=100, ytick={0.1,1,10,100}, yticklabels={99.9,99,90,0}, log ticks with fixed point, y dir=reverse, xlabel={Latency per value (ms, log scale)}, ylabel={Accuracy over both tasks (\%; error on a log scale)}, tick label style={font=\scriptsize}, label style={font=\footnotesize}, grid=major, grid style={gray!20}, legend to name=wildlatencylegend, legend columns=2, legend style={font=\scriptsize, draw=none, /tikz/every even column/.append style={column sep=6pt}}, legend cell align=left]
\addplot[const plot, thick, gray!70, forget plot] coordinates {(0.0007439,25.2) (0.1039,21.9) (0.104,21.5) (16.28,8.58) (54.54,2.34) (279.8,1.08) (310.1,0.945) (1930,0.666)};
\addplot[only marks, mark=*, mark size=1.6pt, color=blue!70!black, fill opacity=0.8] coordinates {(16.28,8.58) (0.104,21.5) (0.1039,21.9) (8.168,24.2) (0.0007439,25.2) (2.816,26.6) (0.0325,28) (0.2201,28.5) (0.02927,28.7) (0.02638,28.9) (0.2204,34.3) (0.43,37.1) (2.87,41.1) (2.127,43.4) (18.98,44.5) (0.02834,51.9) (0.01792,66.4) (0.07729,75.6) (0.08871,75.7) (0.2568,77.1) (2.184,80.9) (0.08038,81.1) (0.009867,84) (0.001204,91.5)};
\addlegendentry{rule-based parser}
\addplot[only marks, mark=triangle*, mark size=1.6pt, color=green!50!black, fill opacity=0.8] coordinates {(7754,2.08) (717.6,2.3) (221.4,2.68) (1303,6) (113.3,5.96) (3331,6) (190,6.68) (1314,11.3) (85.92,15.6) (1241,18) (103.5,20.6) (709.4,20.8) (59.46,21.6) (68.06,25.2) (51.8,32.5)};
\addlegendentry{open LLM (GPU)}
\addplot[only marks, mark=diamond*, mark size=1.6pt, color=red!75!black, fill opacity=0.8] coordinates {(1930,0.666) (998.7,1.25) (1020,3.11)};
\addlegendentry{proprietary LLM (API)}
\addplot[only marks, mark=pentagon*, mark size=1.6pt, color=violet!80!black, fill opacity=0.8] coordinates {(310.1,0.945) (279.8,1.08) (65.33,2.3) (54.54,2.34) (99.25,16.5) (109.7,16.7) (28.3,16.8) (26.97,17.9)};
\addlegendentry{parser, then LLM (cascade)}
\addplot[only marks, mark=diamond, mark size=1.6pt, color=red!75!black, fill opacity=0.8] coordinates {(126,0.8)};
\addlegendentry{1k values per LLM prompt (API)}
\draw[green!50!black, very thin] (axis cs:7754,2.08) -- (axis cs:7754,3.06);
\draw[green!50!black, very thin] (axis cs:717.6,2.3) -- (axis cs:717.6,2.4);
\draw[green!50!black, very thin] (axis cs:221.4,2.68) -- (axis cs:221.4,3.56);
\draw[green!50!black, very thin] (axis cs:1303,6) -- (axis cs:1303,14.9);
\draw[green!50!black, very thin] (axis cs:113.3,5.96) -- (axis cs:113.3,36.2);
\draw[green!50!black, very thin] (axis cs:3331,6) -- (axis cs:3331,8.86);
\draw[green!50!black, very thin] (axis cs:190,6.68) -- (axis cs:190,17);
\draw[green!50!black, very thin] (axis cs:1314,11.3) -- (axis cs:1314,18.2);
\draw[green!50!black, very thin] (axis cs:85.92,15.6) -- (axis cs:85.92,55.2);
\draw[green!50!black, very thin] (axis cs:1241,18) -- (axis cs:1241,31.1);
\draw[green!50!black, very thin] (axis cs:103.5,20.6) -- (axis cs:103.5,51.5);
\draw[green!50!black, very thin] (axis cs:709.4,20.8) -- (axis cs:709.4,25.6);
\draw[green!50!black, very thin] (axis cs:59.46,21.6) -- (axis cs:59.46,52);
\draw[green!50!black, very thin] (axis cs:68.06,25.2) -- (axis cs:68.06,63.4);
\draw[green!50!black, very thin] (axis cs:51.8,32.5) -- (axis cs:51.8,62.8);
\node[font=\scriptsize, inner sep=1pt, fill=white, anchor=south east, xshift=-2pt, yshift=1pt] at (axis cs:16.28,8.58) {dateparser strict: 91.4\%, 16\,ms};
\draw[green!50!black, thin, densely dotted] (axis cs:12,2.68) -- (axis cs:221.4,2.68);
\node[font=\scriptsize, inner sep=1pt, fill=white, anchor=east] at (axis cs:12,2.68) {Qwen3 4B, thinking off: 97.3\%, 0.2\,s};
\node[font=\scriptsize, inner sep=1pt, fill=white, anchor=south east, xshift=-2pt, yshift=1pt] at (axis cs:1930,0.666) {Claude Haiku 5.5: 99.3\%, 1.9\,s};
\addlegendimage{green!50!black, very thin}
\addlegendentry{dispersion across prompts}
\addlegendimage{const plot, thick, gray!70}
\addlegendentry{Pareto frontier}
\end{axis}
\end{tikzpicture}\\[2pt]
\ref{wildlatencylegend}
\caption{Accuracy costs latency: no rule-based configuration scores more than \wdcKneeBothParser\% over both tasks, and every system above it uses a language model and takes longer per value. Every system reads one value per request, except the batched point (1k values per LLM prompt). Latencies are measured with one request in flight; throughput under load is higher (Section~\ref{wild_cost}).}
\label{fig:wild_latency}
\end{figure}
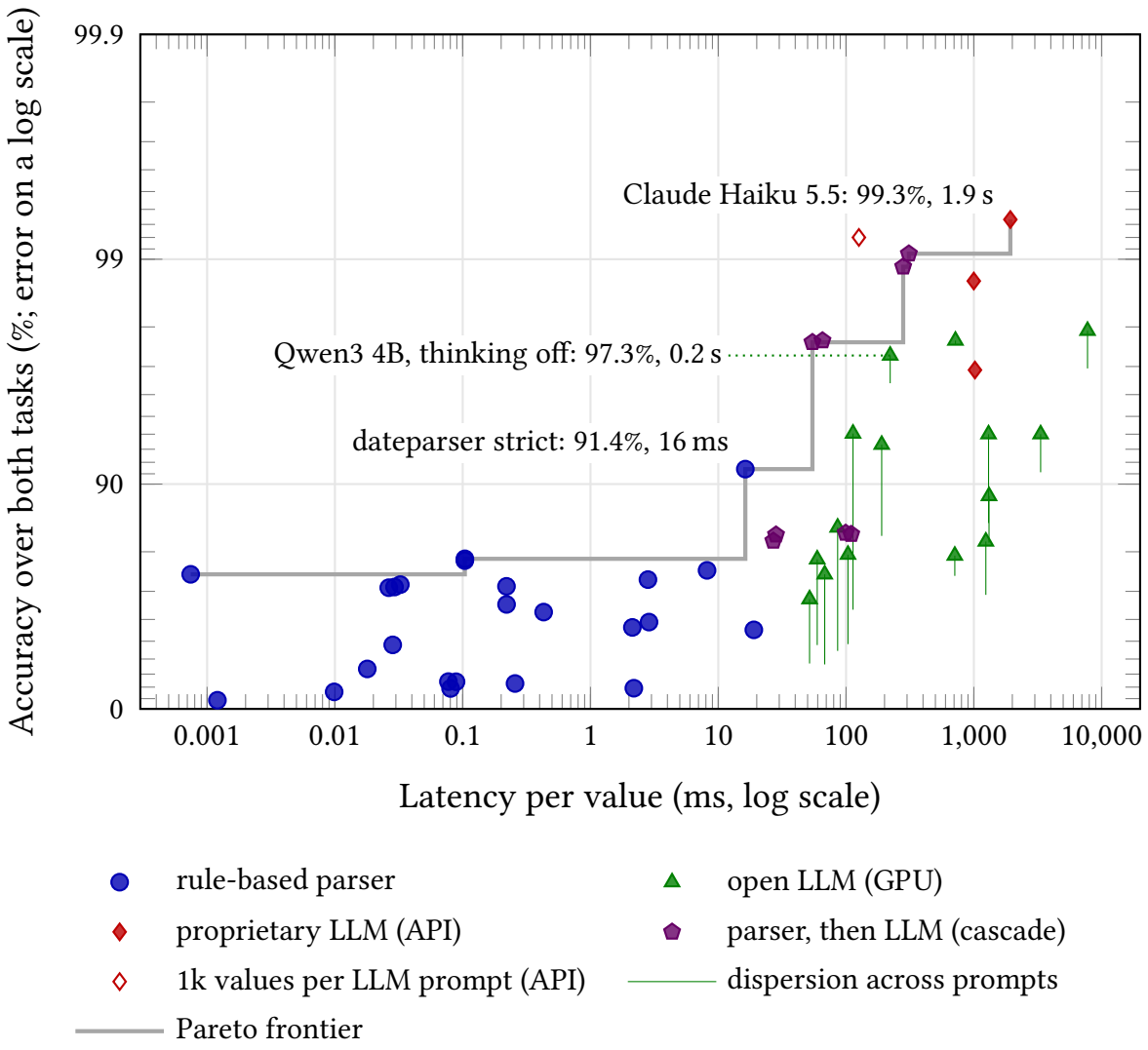
\subsection{Hardware and cost}
\label{wild_cost}

\paragraph{Hardware.} Latencies are measured on a single machine: the parsers on one core of a 16-core AMD
EPYC 7313P, the open models on one NVIDIA RTX 6000 Ada (48\,GB), and the proprietary model APIs are called from the
same machine (located in Zurich, Switzerland).
The benchmark was built with Gemma~4 31B, which runs on Cloud TPUs: five Cloud TPU v4-8 hosts, with 3.2m calls in all,
0.4m to filter and classify the formats (Section~\ref{wild_llm_filter}) and 2.8m to label the bronze tier
(Section~\ref{wild_reference}). Qwen3-Coder 30B-A3B wrote its parsers on the same platform, on one Cloud TPU v4-8 host
with 32 requests in flight; its time per column holds for that load.

\paragraph{Cost.} Cost is for a plain user account without discounts (Table~\ref{tab:wild_cascade}): an API
model at its vendor's list price per token of November 2026, a local model at the on-demand rent of one RTX 6000 Ada
at RunPod, \$0.99 per hour\footnote{\url{https://www.runpod.io/gpu/6000-ada}, accessed 11 November 2026.}, with one request in flight. A parser's CPU time is not priced.
Local models cost far less under load: at saturation (256 requests in flight), Qwen3~4B reads 194 values per second, and a
million values cost \$1.41 instead of \$61.

\begin{table*}[t]
\centering
\caption{Cascades, a rule-based parser followed by a language model, composed per string on the whole silver tier.
\emph{Parsing}, \emph{Abstention}, \emph{Both}: accuracy (\%, occurrence-weighted; $\pm$: half the width of the 95\% interval). \emph{Routed}: share of
occurrences sent to the model, the parser's correct abstentions plus its false rejections. \emph{Residual}: \emph{Silent} of the parser (Table~\ref{tab:wild_error_classes}). \emph{Oracle}: accuracy over both
tasks if the model received only the values that the parser gets wrong. \emph{Latency}, \emph{Cost}: composed latency and cost per million values
(Sections~\ref{systems_cascade} and~\ref{wild_cost}). Table~\ref{tab:wild_error_classes} reports one prompt per model, chosen on the prompt-selection set and scored on the test set; the prompts here are fixed and scored on the whole tier, so accuracy and latency differ.}
\label{tab:wild_cascade}
\footnotesize
\setlength{\tabcolsep}{4pt}
\begin{tabular}{@{}lrrrrrrrr@{}}
\toprule
\textbf{Configuration} & \textbf{Parsing (\%)} & \textbf{Abstention (\%)} & \textbf{Both (\%)} & \textbf{Routed (\%)} & \textbf{Residual (\%)} & \textbf{Oracle (\%)} & \textbf{Latency (ms)} & \textbf{Cost (\$/M)} \\
\midrule
dateparser, strict & 90.0 & 99.2 & $91.4_{\pm 2.4}$ & & & & 16 & \\
dateparser & 89.9 & 1.1 & $75.8_{\pm 2.4}$ & & & & 8.2 & \\
\addlinespace
Claude Haiku 5.5, direct prompt & \textbf{99.4} & 99.5 & $\mathbf{99.4}_{\pm 0.7}$ & & & & 1011 & 58 \\
Claude Haiku 5.5, conventions prompt & 99.1 & \textbf{99.9} & $99.3_{\pm 0.8}$ & & & & 921 & 71 \\
Qwen3 4B, thinking off, direct prompt & 98.7 & 92.1 & $97.6_{\pm 2.0}$ & & & & 221 & 61 \\
Qwen3 4B, thinking off, conventions prompt & 89.6 & 99.1 & $91.1_{\pm 3.7}$ & & & & 208 & 57 \\
\addlinespace
dateparser, strict $\to$ Claude, direct prompt & 99.0 & 99.2 & $99.1_{\pm 0.8}$ & 24.1 & 0.4 & \textbf{99.6} & 310 & 14 \\
dateparser, strict $\to$ Claude, conventions prompt & 98.8 & 99.6 & $98.9_{\pm 0.8}$ & 24.1 & 0.4 & 99.4 & 280 & 17 \\
dateparser, strict $\to$ Qwen3 4B, direct prompt & 98.8 & 91.8 & $97.7_{\pm 2.1}$ & 24.1 & 0.4 & 99.5 & 65 & 13 \\
dateparser, strict $\to$ Qwen3 4B, conventions prompt & 97.4 & 98.8 & $97.7_{\pm 2.1}$ & 24.1 & 0.4 & 98.1 & 55 & 11 \\
\addlinespace
dateparser $\to$ Claude, direct prompt & 99.0 & 1.4 & $83.5_{\pm 0.8}$ & 8.5 & 16.0 & 99.5 & 99 & 4.94 \\
dateparser $\to$ Claude, conventions prompt & 98.8 & 1.6 & $83.3_{\pm 0.9}$ & 8.5 & 16.0 & 99.4 & 110 & 6.09 \\
dateparser $\to$ Qwen3 4B, direct prompt & 98.8 & 0.9 & $83.2_{\pm 1.1}$ & 8.5 & 16.0 & 98.4 & 28 & 5.54 \\
dateparser $\to$ Qwen3 4B, conventions prompt & 97.4 & 1.0 & $82.1_{\pm 2.1}$ & 8.5 & 16.0 & 98.0 & 27 & 5.17 \\
\bottomrule
\end{tabular}
\end{table*}

\section{Results and Discussion}
\label{results}

\subsection{No tested rule-based parser passes \texorpdfstring{\wdcKneeBothParser\%}{91.4\%}}
\label{disc_latency}
The first finding is a limit of the tested rule-based configurations (Table~\ref{tab:wild_error_classes},
Figure~\ref{fig:wild_latency}). None of the \wdcConfigs{} rule-based configurations
scores more than \wdcKneeBothParser\% over both tasks; every configuration with a higher score uses a language model, which incurs
latency and/or API costs. On the parsing
task alone, none scores more than \wdcRuleParseCeiling\%.
The intervals of the five highest-scoring language models overlap, so Table~\ref{tab:wild_error_classes} leaves their
order open.
The \wdcKneeBothParser\% limit holds on hand-checked labels. On the gold tier alone, the five best language models and dateparser in strict
mode each score within \wdcGoldTopMove\% of Table~\ref{tab:wild_error_classes}.

\paragraph{Practical solutions.} Two ways lower a language model's latency per value and keep most of its accuracy: a
rule-based parser in front of it (Section~\ref{results_cascade}) and a Python parser written by a language model
(Section~\ref{results_columns}). Packing many values into one prompt (Section~\ref{results_packing}) does so for Claude
Haiku~5.5 but not for Qwen3~4B.

\subsubsection{A rule-based parser followed by a language model}
\label{results_cascade}

Behind dateparser in strict mode, Claude Haiku~5.5 keeps its accuracy (\wdcCascStrictClaudeBoth\% against 99.4\% over
both tasks) at a third of its latency and a quarter of its cost per value (Table~\ref{tab:wild_cascade}). Behind default
dateparser, which fills in incomplete values instead of passing them on, the same cascade scores 83.5\%.
Behind dateparser in strict mode, Qwen3~4B also keeps its accuracy, at a third of its latency
(Table~\ref{tab:wild_cascade}).
In a cascade, every value declined by the parser is passed on, so the language model decides abstention. The model's
prompt should therefore state when to abstain (Table~\ref{tab:wild_cascade}).

\subsubsection{A parser written per column}
\label{results_columns}
After seeing 100 values of a column, Claude Haiku~5.5 writes a parser in 22.5\,s that then reads each value in
11\,\textmu s, against 1.0\,s when the model reads the value itself. Its accuracy is reported in
Section~\ref{results_column_level}.

\subsubsection{Packing many values into one prompt}
\label{results_packing}
Many values can also be packed into one prompt (Table~\ref{tab:wild_packing}). Claude Haiku~5.5 keeps its accuracy up to
1,000 values per prompt, and its latency per value falls from 1,195 to \wdcBatclaudeKthousandMs\,ms.
Qwen3~4B loses accuracy, down to \wdcBatqwenKthousandBoth\%, or
\wdcBatqwenfamKthousandBoth\% when the values of a prompt share one family.
Packing is not among the recommendations because it only held for one model.

\subsection{Silent errors are frequent}
\label{intro_silent}
The second finding is silent errors: a wrong or made-up datetime, returned without warning (column \emph{Silent err.} of
Table~\ref{tab:wild_error_classes}; examples in Table~\ref{tab:intro_abstain}). Of the \wdcRuleParsersWord{} rule-based
parsers in their default configuration, \wdcSilentPoolWord{} make them on at least \wdcSilentPoolThreshold\% of the
records, most often by giving a bare time of day a date.
Complete dates are misread too: Natty, in its default configuration, returns a wrong datetime for a complete date in
15.5\% of the records.
Because nothing signals the error, the ingestion risk lies in the values a pipeline accepts, not in those it rejects.

\paragraph{Practical solution.} Enable the strict setting (\texttt{STRICT\_PARSING} in dateparser). It turns dateparser's silent errors on values without a
complete date into abstentions at no cost in parsing accuracy (Table~\ref{tab:wild_error_classes}), but it is off by
default.

\subsection{Accuracy disperses widely}
\label{intro_choice}
{\setlength{\emergencystretch}{1.5em}%
The third finding is dispersion: over both tasks, accuracy ranges from 8.5\% to 99.3\% across the configurations
(Table~\ref{tab:wild_error_classes}), so the choice of parser is consequential. A language model's accuracy also
depends strongly on its prompt (Figure~\ref{fig:wild_latency}).
For example, Qwen3~4B loses 6.5\% over both tasks when the labelling conventions are added to its prompt
(Table~\ref{tab:wild_cascade}).\par}

{\setlength{\emergencystretch}{1.5em}%
\paragraph{Practical solution.} Before deployment, the ingestion pipeline should be evaluated on a sample of the expected
datetimes.\par}

\subsection{Column-level results}
\label{results_column_level}
A language model that reads every value of a column is accurate but slow. It can instead see a few values of the
column and write a parser for it once; the question is how well this parser reads the values it has not seen.
In the following experiment, after seeing a single value of a single-format column, Claude Haiku~5.5 writes a Python parser that gets 91\% of the
other dates right, and 93 to 95\% after having seen 10 to 1,000 values (Table~\ref{tab:columns_single_format}). For comparison,
dateparser in strict mode, which reads each of these dates on its own and makes no use of the values shown, gets 77\%
right. %
The open model Qwen3-Coder writes weaker parsers (58 to 72\%). Of the five rule-based parsers
that infer one format per column, the best, lubridate, reads 81\% of the dates correctly after 100 values (Table~\ref{tab:columns_single_format}). Columns that
mix several formats are left to future work.
\begin{table}[!h]
\centering
\caption{Packing $k$ values into one prompt: accuracy over both tasks (\%; $\pm$: half the width of the 95\% interval) on
the silver tier. The packed prompt differs from that of Table~\ref{tab:wild_error_classes}, so $k=1$ does too. Bold: the
best score of each column.}
\label{tab:wild_packing}
\scriptsize
\setlength{\tabcolsep}{3pt}
\begin{tabular}{@{}lrrrr@{}}
\toprule
\textbf{Values per prompt} ($k$) & \textbf{1} & \textbf{10} & \textbf{100} & \textbf{1,000} \\
\midrule
Claude Haiku 5.5, values drawn at random & $\mathbf{98.6}_{\pm 2.0}$ & $\mathbf{99.5}_{\pm 0.5}$ & $\mathbf{99.3}_{\pm 0.8}$ & $98.8_{\pm 1.5}$ \\
Claude Haiku 5.5, one family per prompt & -- & $99.4_{\pm 0.8}$ & $99.2_{\pm 0.6}$ & $\mathbf{99.2}_{\pm 0.6}$ \\
Qwen3 4B, thinking off, values drawn at random & $96.7_{\pm 2.1}$ & $85.7_{\pm 6.4}$ & $83.0_{\pm 3.8}$ & $51.6_{\pm 5.5}$ \\
Qwen3 4B, thinking off, one family per prompt & -- & $91.9_{\pm 3.7}$ & $92.0_{\pm 3.8}$ & $71.8_{\pm 4.5}$ \\
\bottomrule
\end{tabular}
\end{table}

\begin{table}[!h]
\centering
\caption{After seeing $N$ values of a single-format column, an LLM writes a Python parser, which is then
evaluated on up to 100 held-out values of the column. This mimics an ETL workload where only a sample of the values fits
into the LLM's context window. The second block shows rule-based parsers that infer one format from the same $N$
values; pandas uses the first value only and DuckDB reads the whole column, so $N$ has little effect on them. The
numbers are parsing accuracy (\%).}

\label{tab:columns_single_format}
\footnotesize
\begin{tabular}{@{}lrrrr@{}}
\toprule
 & \multicolumn{4}{c@{}}{\textbf{Values shown ($N$)}} \\
\cmidrule(l){2-5}
 & 1 & 10 & 100 & 1,000 \\
\midrule
\multicolumn{5}{@{}l}{\emph{Parser written by a language model}} \\
\quad Claude Haiku~5.5 & 91.3 & 94.9 & 93.0 & 94.7 \\
\quad Qwen3-Coder 30B & 67.1 & 71.7 & 68.2 & 58.1 \\
\addlinespace
\multicolumn{5}{@{}l}{\emph{Format inferred by a rule-based parser}} \\
\quad lubridate & 76.0 & 81.4 & 81.4 & 81.4 \\
\quad pandas, \texttt{utc=True} & 68.0 & 68.0 & 68.0 & 68.0 \\
\quad hi-dateinfer & 38.6 & 61.1 & 64.6 & 64.1 \\
\quad Polars & 37.2 & 27.8 & 27.3 & 20.0 \\
\quad DuckDB & 27.4 & 27.4 & 27.0 & 25.8 \\
\bottomrule
\end{tabular}
\end{table}

\subsection{Contamination analysis}
\label{results_contamination}

No evidence of contamination is found for \wdcPertTopWord{} of the strongest language models. As
WDC is web data that the models may have been trained on, 4,771 strings of the parsing task are each rewritten with another date in the same surface form, giving a string that is not in the
benchmark; for example: {\wildtt Sunday, June 25, 2023 - 04:26} becomes {\wildtt Monday, April 21, 2031 - 04:26}.
Between the published and the rewritten strings, the accuracy of these models changes by at most 0.8\%, and that of
the rule-based parsers, which cannot have memorized a value, by at most 1.4\%.

\subsection{Order-ambiguous dates}
\label{results_ambiguous_dates}
Order-ambiguous dates such as \texttt{03/04/2020} were excluded from both tasks: only the source knows which of the two
readings it means, so a system that returns either one guesses. Yet they are \wdcOrderAmbiguousOfPool\% of the records
the pool would otherwise hold, and a pipeline still has to load them; a wrong guess is a silent error that swaps day
and month.
The result is poor: every rule-based parser stays silent about the ambiguity, and of three language models only
Claude Haiku~5.5 flags nearly all of these dates when asked. In detail, on 1,999 sampled records, this section measures
whether a system signals the ambiguity, and which order it picks otherwise. No rule-based configuration signals the ambiguity: each returns one date, or no answer.
In 19 languages, 99.5\% of 9.2m unambiguous dates put the day first. On values tagged with one of these languages,
seven of the sixteen parsers, in their default settings, still read at least 98.8\% of the ambiguous dates month first.
Told to answer \texttt{AMBIGUOUS} when a value does not settle the order of day, month and year, Claude Haiku~5.5 flags
96.9\% of the records, GPT-5.4 mini 69.2\% and Qwen3~4B with thinking off only 7.7\%.
That instruction causes few false alarms: on dates with one valid reading, such as \texttt{25/04/2020}, the three models
answer \texttt{AMBIGUOUS} for 0.4\%, 2.8\% and 3.7\% of the records.

\section{Failure Analysis}
\label{failure_analysis}
\paragraph{A few forms defeat every rule-based configuration tested.} \wdcIntroAllFailWord{} of the ten strings of Table~\ref{tab:intro_examples} are misread or
falsely rejected by all \wdcConfigs{} rule-based configurations. Each is a common format with one token out of place, such as a local AM/PM word, a zone
name glued between date and time or a doubled offset sign.

\paragraph{Non-English names.} Of the 16 rule-based parsers, only dateparser reads non-English month names reliably.
Where the names are in a non-Latin script, it reads 98.7\% of the dates correctly, and every other rule-based
configuration at most 0.1\%; the three strongest language models read at least 98.9\%.

\paragraph{Zones.} dateutil drops some zone abbreviations without an error. dateutil reads only \wdcCauseZonesAcc\% of the
month-first dates with a weekday, a time and a zone correctly. For {\wildtt \wdcCauseZonesIn}, dateutil returns
{\wildtt \wdcCauseZonesOut}, the right date and time without the offset of JST.

\paragraph{Broken ISO~8601.} \wdcBrokenIsoLoss\% of the records that dateparser fails to parse are broken ISO~8601
(Section~\ref{wild_filtering}), for example with a malformed offset, such as {\wildtt \wdcCauseIsoIn}. %
Broken ISO~8601 alone accounts for more than half of the gap between dateparser in strict mode and the best language
model. dateparser reads only \wdcCauseIsoAcc\% of the broken
ISO~8601 datetimes with a time zone correctly. Language models fail on zones too: GPT-5.4 mini, for example, reads
{\wildtt \wdcCauseLlmIn} as {\wildtt \wdcCauseLlmOut}, the winter offset of a zone during summer time. %

\paragraph{12-hour markers.} dateutil reads only
\wdcCauseMarkerAcc\% of the day-first month-name dates with a 12-hour time correctly. The most frequent string lost there is
{\wildtt \wdcCauseMarkerIn}, a 24-hour time followed by a PM marker: dateutil leaves it unanswered, as do pandas,
PostgreSQL and \texttt{Date.parse}.

\paragraph{Glued tokens.} In some values, a zone name is glued between the date and the time, as in
{\wildtt \wdcCauseGluedIn}. The best rule-based configuration on these values, Natty, reads \wdcGluedBest\% of such values correctly, and
dateparser reads \wdcGluedDateparser\%. For this example, dateparser gives no answer, and PostgreSQL returns the time with
the offset of UTC.

\section{Limitations}
\label{limitations}
\paragraph{Labels.} The labels are LLM inferences, in doubt for \wdcDoubtSilver\% of the records in the gold and silver
tiers and \wdcDoubtBronze\% in the bronze tier (Section~\ref{wild_reference}). The calendar is inferred once per format, so an
estimated 3.3m Persian dates (1.5\% of the pool) remain, with inconsistent labels that the estimate above leaves out.
Nearly all share one format with Gregorian dates, of which the silver tier holds three strings, all Gregorian. Removing the
Persian records from the weights moves no score over both tasks by more than 1.3\%. The gold tier was checked by the authors
alone, without a second annotator.
Neither labelling model is among the evaluated configurations.
Claude Haiku~5.5 shares a vendor with a reader, Claude Opus~5.5, yet shows no significant lead over GPT-5.4 mini on
the references that model read.
A zone abbreviation with several meanings, such as \texttt{IST} (India, Israel or Ireland), keeps one reference offset, and the scorer also accepts
the abbreviation's other offsets. Section~\ref{wild_scoring} gives the ranking without the time zone.

\paragraph{Scope.} WDC covers a single crawl, October 2024, of the pages with schema.org markup containing web values only. Enterprise data is not represented.
Of the date values in a frame of public CSV files, 97.5\% follow a pattern of the benchmark, but the files add
266 patterns the benchmark lacks (Section~\ref{wild_descriptives}), and other tabular sources likely hold more. Tabular data has too many sources for a comprehensive collection within this work; adding
their patterns is future work.

Order-ambiguous dates, \wdcOrderAmbiguousOfPool\% of what the pool would otherwise hold, are excluded from both tasks.
Section~\ref{results_ambiguous_dates} evaluates them separately.
A single-format column with a month name holds that one month, so a written parser is tested on that month alone.

\paragraph{Construction.} Only properties typed Date, DateTime or Time are read.
The three LLM filters are conservative: they drop
\wdcCoverage\% of the records that Claude Opus~5.5 would keep, mostly values with a zone name, so the benchmark may be slightly
easier than the web (Section~\ref{wild_llm_filter}). A template value counts once
per page, so large sites weigh most.

\paragraph{Systems.} The parsers run in their defaults and selected variants, and the open models that read one value at a time have up to 14B parameters; a
tuned configuration or a larger model may do better.
Other rule-based parsers, such as ClickHouse \texttt{parseDateTimeBestEffort}, PHP \texttt{strtotime} and Duckling,
were not tested. HeidelTime runs without a part-of-speech tagger, for licence and
compatibility reasons. Except for Qwen3-Coder, latencies are measured on one machine and, for the proprietary models, from one site, Zurich.
For Table~\ref{tab:columns_single_format}, a language model wrote each parser once. A second attempt could yield a
different parser, so small differences between the scores of Table~\ref{tab:columns_single_format} may be due to chance.

\section{Conclusion}
\label{conclusion}
MESSY DATETIMES measures datetime normalization on values as published on the web.
Three recommendations follow from the results.
First, where a rule-based parser has a strict setting, the parser should run in that setting, which leaves a value without a complete date unanswered
(Section~\ref{intro_silent}).
Second, where a language model can be used, a strict parser should answer first and hand only its unanswered values
to the model (Section~\ref{results_cascade}).
Third, for a column whose values share one format, a language model should write the parser once for the
column (Section~\ref{results_columns}).
The labelled corpus is released for reproducibility and future research, with a container whose image and verbs are
given below (Table~\ref{tab:container}).

\section*{Artifact}
\begin{table}[h]
\caption{The benchmark container, run as \texttt{messy-datetimes} \emph{verb}: inspect the systems and the comparator,
reproduce the experiments on the released tiers, or rebuild bronze and silver from a WDC release.}
\label{tab:container}
\scriptsize
\setlength{\tabcolsep}{4pt}
\begin{tabular*}{\columnwidth}{@{\extracolsep{\fill}}l p{0.80\columnwidth}@{}}
\toprule
\textbf{Verb} & \textbf{What it does} \\
\midrule
\multicolumn{2}{@{}l}{\textit{Inspect}} \\
\texttt{parsers} & List the 27 parser configurations and their settings (Table~\ref{tab:wild_error_classes}) \\
\texttt{models} & List the 15 language models, their settings and selected prompts (Section~\ref{systems_llms}) \\
\texttt{prompts} & Print every prompt verbatim \\
\texttt{compare} & Compare one answer with one reference (Section~\ref{wild_scoring}) \\
\midrule
\multicolumn{2}{@{}l}{\textit{Reproduce}} \\
\texttt{run} & Run a system over a tier, timing each value \\
\texttt{score} & Score answers on a tier or on the columns (Section~\ref{wild_scoring}) \\
\texttt{sample} & Draw a stratified sample; the defaults redraw silver (Section~\ref{wild_samples}) \\
\texttt{cascade} & Compose a parser followed by a language model (Section~\ref{systems_cascade}) \\
\texttt{batch} & Run and score $k$ values per prompt (artefact README) \\
\texttt{columns} & Draw the columns (Section~\ref{systems_columns}) \\
\texttt{generate} & Have a language model write a parser per column and $k$ \\
\texttt{transduce} & Have a language model answer a column's $k$ values in one prompt \\
\texttt{infer} & Infer one format per column and $k$, then parse with it \\
\texttt{coverage} & Coverage of public tabular files by the pool (Section~\ref{wild_descriptives}) \\
\texttt{contamination} & Score answers on the original and the rewritten samples (Section~\ref{results_contamination}) \\
\texttt{ambiguous} & Order-ambiguous dates, scored apart (Section~\ref{results_ambiguous_dates}) \\
\midrule
\multicolumn{2}{@{}l}{\textit{Rebuild}} \\
\texttt{scan} & Read a WDC release and keep its non-canonical values (Table~\ref{tab:wild_filtering}) \\
\texttt{pool} & Apply the other filters of Table~\ref{tab:wild_filtering} and build the pool \\
\texttt{label} & Label a tier with the readers (Section~\ref{wild_reference}) \\
\bottomrule
\end{tabular*}
\end{table}

The image {\scriptsize\urlstyle{tt}\url{ghcr.io/edgaere/messydatetimes:1.0.19}} holds every
parser runtime; the verb follows the image name (Table~\ref{tab:container}), and the tiers download into the mounted
\texttt{/data} on first use. Every verb and its options:\\
{\scriptsize\urlstyle{tt}\url{https://github.com/EdGaere/MessyDateTimes/tree/main/artifact}}

\begin{acks}
Research supported with Cloud TPUs from Google's TPU Research Cloud (TRC), which ran the 3.2m Gemma calls that built
the benchmark. Without Google's support, research at this scale would not have been possible.
The authors thank Philipp Sauter from ETH Zurich IT Services.
\end{acks}

\bibliographystyle{ACM-Reference-Format}
\bibliography{references}

\end{document}